\documentclass[11pt,a4paper]{article}

\usepackage[margin=1in, headheight=14pt]{geometry}

\usepackage[T1]{fontenc}
\usepackage[utf8]{inputenc}
\usepackage{lmodern}
\usepackage{amssymb}
\usepackage{microtype}

\usepackage{amsmath}
\usepackage{bm}
\usepackage{graphicx}
\usepackage{booktabs}
\usepackage{array}
\usepackage{tabularx}
\usepackage{subcaption}
\usepackage{listings}
\usepackage{xcolor}
\usepackage{tcolorbox}
\usepackage{rotating}
\usepackage{makecell}
\usepackage{algorithm}
\usepackage{algpseudocode}
\usepackage{multirow}

\usepackage{authblk}
\usepackage[numbers,sort&compress]{natbib}

\usepackage{titlesec}
\usepackage{fancyhdr}
\makeatletter
\renewcommand{\maketitle}{%
  \thispagestyle{plain}%
  \begin{center}
    \rule{\linewidth}{2pt}\\[0.5em]
    {\LARGE\bfseries \@title \par}
    \rule{\linewidth}{0.8pt}\\[1.0em]
    {\large \@author \par}
    \vskip 0.5em
    {\small\textit{arXiv preprint.} \quad (\@date)\par}
  \end{center}
  \vskip 1.2em
}
\makeatother

\usepackage[colorlinks=true, linkcolor=blue!60!black, citecolor=blue!60!black, urlcolor=blue!60!black]{hyperref}
\usepackage[nameinlink,noabbrev]{cleveref}

\newcommand{\pkg}[1]{\texttt{#1}}
\newcommand{\ten}[1]{\bm{#1}}
\newcommand{\F}{\ten{F}}
\newcommand{\R}{\ten{R}}
\newcommand{\U}{\ten{U}}
\newcommand{\PK}{\ten{P}}
\newcommand{\sig}{\ten{\sigma}}
\newcommand{\sighat}{\hat{\ten{\sigma}}}
\newcommand{\depshat}{\Delta\hat{\ten{\varepsilon}}}
\newcommand{\cmath}[1]{\text{\color{green!45!black}$#1$}}

\title{\textbf{\pkg{dolfinx\_explicit}: An Open-Source 3D Explicit Finite-Strain Solver in DOLFINx with an Abaqus-Compatible \texttt{VUMAT} Bridge}}

\author{
    Bhanu Pratap Sharma\textsuperscript{1,*}, Abhijit Gogulapati\textsuperscript{2} \\
    \small \textsuperscript{1}Nantes Universit\'{e}, \'{E}cole Centrale Nantes, CNRS, GEM, UMR 6183, F-44000 Nantes, France \\
    \small \textsuperscript{2}Department of Aerospace Engineering, Indian Institute of Technology Bombay, Mumbai, India \\
    \small \textsuperscript{*}Corresponding author: \texttt{bhanups1991@gmail.com} \\
    \small Website: \url{https://bhanups1991.github.io/about/}
}
\date{December 14, 2026}

\begin{document}

\maketitle

\begin{abstract}
We present \pkg{dolfinx\_explicit}, an open-source 3D finite-strain explicit solid dynamics solver built on FEniCSx/\pkg{DOLFINx} and \pkg{PETSc}. The solver combines a Total Lagrangian central-difference leapfrog scheme with Green--Naghdi co-rotational kinematics, cell-wise $\bar{\F}$ volumetric projection, linear--quadratic bulk viscosity, and stretch-adaptive CFL time-step control. A two-layer Fortran~2003 \texttt{iso\_c\_binding} and Python \texttt{ctypes} bridge couples this framework directly to compiled Fortran \texttt{VUMAT} subroutines. Persistent Fortran-contiguous workspaces eliminate per-step heap allocations, while bridge-level OpenMP \texttt{NBLOCK} sub-block chunking parallelizes constitutive updates across threads. Consequently, unmodified, ABI-compliant Abaqus \texttt{VUMAT} routines execute under hybrid MPI+OpenMP parallelism without C++ rewrites or source-level OpenMP directives. A 37-test automated \texttt{pytest} suite verifies 2D/3D frame indifference, analytical PK1 tractions, discrete energy conservation, bit-for-bit OpenMP chunking invariance, and machine-precision MPI-vs.-serial invariance. We further verify and validate the framework across three 3D dynamic benchmarks: OFHC copper Taylor anvil impact (Johnson--Cook viscoplasticity), a large-rotation Neo-Hookean twisting column, and an impulsively loaded clamped Al~6061-T6 beam. On the Taylor anvil benchmark, \pkg{dolfinx\_explicit} closely matches both experimental measurements and \pkg{Abaqus/Explicit}~6.25 predictions. It achieves strong MPI scaling up to $32$ cores ($81.7\%$ coarse-mesh and $95.2\%$ fine-mesh parallel efficiency) and near-linear Fortran-kernel OpenMP scaling ($3.86\times\text{--}3.93\times$ on $4$ threads; $3.11\times$ end-to-end bridge speedup). While \pkg{Abaqus/Explicit} remains $6.9\times\text{--}25.9\times$ faster in total wall-clock time, \pkg{dolfinx\_explicit} executes $3.16\times\text{--}4.73\times$ more increments under its conservative CFL policy. Normalized per time step at $32$ cores, \pkg{dolfinx\_explicit} is only $1.74\times\text{--}2.18\times$ slower, with the remaining gap stemming from Python-level time-stepping overhead.
\end{abstract}
\noindent\textbf{Keywords:} Explicit finite element method; Finite-strain plasticity; DOLFINx; Abaqus \texttt{VUMAT}; OpenMP/MPI parallelization; Dynamic impact.

\section{Introduction}
\label{sec:introduction}

\subsection{Motivation}
\label{sec:motivation}

Explicit finite element methods are the standard numerical tool for high-rate solid dynamics, including impact, blast-wave mitigation in cellular solids, and large-deformation plastic wave propagation~\citep{belytschko2014nonlinear}. Because the conditionally stable central-difference scheme avoids global tangent-stiffness assembly and linear solves at every step, explicit solvers scale naturally to large three-dimensional meshes. Additionally, they handle severe geometric and material nonlinearities without iterative convergence failures. Typical examples include high-velocity metallic impact, large-strain rubberlike torsion, and cellular compaction reaching $\sim60-70\%$ nominal strain at densification.

In practice, however, computational solid dynamics research still relies heavily on proprietary commercial packages such as \pkg{Abaqus/Explicit} and \pkg{LS-DYNA}. While these platforms are mature and well-validated, their closed-source architectures limit algorithmic transparency and restrict custom changes to time-integration or kinematic formulations. This opacity also impedes full reproducibility in academic publications. Meanwhile, decades of constitutive modeling research have been encoded in standardized Fortran user-material subroutines, most notably the Abaqus \texttt{VUMAT} interface. Rewriting these validated routines for each new finite element framework duplicates extensive verification effort and breaks compatibility with existing \pkg{Abaqus/Explicit} workflows.

Modern open-source finite element environments, particularly FEniCSx/\pkg{DOLFINx}~\citep{baratta2023dolfinx}, offer expressive Unified Form Language (UFL) abstractions, native MPI mesh partitioning, and scalable \pkg{PETSc} parallel backends. Yet \pkg{DOLFINx} does not ship with a built-in explicit finite-strain solid dynamics driver, nor does it natively execute compiled Fortran \texttt{VUMAT} kernels. Existing efforts to integrate external constitutive laws into FEniCSx, such as the framework of~\citet{rosenbusch2025integrating}, target small-strain kinematics and pointwise \texttt{UMAT}-style interfaces. They do not support objective finite-strain formulations or the vectorized, quadrature-block (\texttt{NBLOCK}) execution model required for high-throughput explicit dynamics.

Closing this gap requires more than a basic central-difference time-stepping loop. A practical open-source explicit solver must combine objective three-dimensional finite-strain kinematics (polar decomposition, co-rotational strain increments, and first Piola--Kirchhoff stress pull-backs) with volumetric locking mitigation, shock stabilization, and dynamic CFL time-step control. It also requires a low-overhead, thread-safe \texttt{VUMAT} bridge that exploits hybrid MPI+OpenMP parallelism without forcing users to modify legacy Fortran subroutines. These requirements directly motivated \pkg{dolfinx\_explicit}, an open-source 3D explicit finite-strain solver and Abaqus-compatible \texttt{VUMAT} bridge built on \pkg{DOLFINx}.

\subsection{Literature Review}
\label{sec:literature_review}

Explicit finite element formulations for nonlinear solid dynamics are typically built on the central-difference time-integration scheme with lumped mass matrices, which eliminates the need to factorize or solve a global system at each increment, at the cost of conditional stability~\citep{belytschko2014nonlinear}. Under finite deformations and large rigid-body rotations, rate-form (hypoelastic-type) constitutive updates, including hypoelastic--plastic models, must be formulated with an objective stress rate to preserve frame indifference~\citep{holzapfel2000nonlinear}. Building on incrementally objective stress-integration frameworks~\citep{hughes1980finite}, commercial explicit codes such as \pkg{Abaqus/Explicit}~\citep{abaqus2022} adopt a Green--Naghdi co-rotational formulation based on the polar decomposition $\F = \R\U$ for user-defined \texttt{VUMAT} subroutines (whereas most built-in continuum models employ the Jaumann rate~\citep{AbaqusTheoryGuide}), passing the co-rotational strain increment $\depshat$ to the routine and rotating the returned co-rotational Cauchy stress $\sighat$ back to the spatial configuration. Because commercial solvers remain proprietary and restrict access to their core kinematics and time-integration loops, substantial effort has been directed toward open-source alternatives.

Several established open-source platforms support nonlinear and explicit solid dynamics. Dedicated Fortran explicit solvers such as \pkg{OpenRadioss}~\citep{openradioss} provide mature impact and contact capabilities. By contrast, general-purpose codes such as \pkg{CalculiX}~\citep{dhondt2004finite}, although equipped with an explicit $\alpha$-method functionality, focus primarily on implicit analysis and lack MPI parallelism or a direct \texttt{VUMAT} plugin interface. Among C++ frameworks, \pkg{deal.II}~\citep{arndt2021dealii}, \pkg{MFEM}~\citep{anderson2021mfem}, and \pkg{Ratel}~\citep{atkins2026ratel} offer matrix-free or partial-assembly solid integrators. Modular multi-physics and Python-bound platforms such as \pkg{MOOSE}~\citep{permann2020moose} and \pkg{Akantu}~\citep{richart2024akantu} also support explicit dynamics, with \pkg{MOOSE} relying on assembled, row-summed mass operators. However, monolithic Fortran codebases offer limited flexibility for prototyping custom variational formulations, while compiled C++ frameworks entail higher implementation and build-cycle overhead during rapid methodological development. Direct interoperability with external explicit user-material libraries is also uncommon: \pkg{MOOSE}'s Abaqus interface targets \texttt{UMAT} rather than \texttt{VUMAT}, and \pkg{Ratel}~\citep{atkins2026ratel} relies on built-in C99 kernels. Conversely, UFL-based Python environments such as \pkg{Firedrake}~\citep{rathgeber2016firedrake} and FEniCSx/\pkg{DOLFINx}~\citep{baratta2023dolfinx} enable rapid symbolic variational prototyping on MPI-parallel \pkg{PETSc} backends. For \pkg{Firedrake}, \pkg{Irksome}~\citep{farrell2021irksome,kirby2025irksome} automates time stepping, having expanded from fully implicit Runge--Kutta schemes to explicit Runge--Kutta and implicit Runge--Kutta--Nystr\"om methods. Yet neither \pkg{Firedrake} nor \pkg{DOLFINx} ships with a native 3D explicit finite-strain solid dynamics driver.

Existing \pkg{DOLFINx} packages cover implicit finite-strain elastodynamics (\pkg{Ambit}~\citep{hirschvogel2024ambit}), elastic and nonlinear wave propagation (\pkg{elastodynamicsx}~\citep{mora2023elastodynamicsx}). However, no standalone 3D finite-strain explicit solid dynamics solver currently exists for \pkg{DOLFINx}. Instead, individual workflow components are split across separate tools. For general-purpose explicit ODE integration, \pkg{petsc4py} exposes PETSc's \texttt{TS} (Time Stepper) module~\citep{abhyankar2018petsc}. At the variational-assembly layer, wrappers such as \pkg{dolfiny}~\citep{dolfiny} streamline coupled-field residual assembly over \pkg{DOLFINx}'s native MPI primitives. Yet neither tool provides an integrated explicit solid-dynamics pipeline combining quadrature-point co-rotational kinematics (polar decomposition and objective strain-increment updates), $\bar{\F}$ volumetric projection, artificial shock bulk viscosity, and dynamic CFL time-step scaling based on the dilatational wave speed and deformed element lengths (estimated via the minimum principal stretch $\lambda_{\min}$ of $\U$). 

At the constitutive layer, \pkg{dolfinx\_materials}~\citep{bleyer2024dolfinxmaterials} couples \pkg{MFront}~\citep{helfer2015introducing} and \pkg{MGIS}~\citep{helfer2020mgis} to \pkg{DOLFINx} to provide solver-agnostic quadrature-point material laws. However, this stack targets \pkg{MFront}-authored behaviors or requires custom \pkg{MFront} wrapper bindings around external Fortran routines. It does not natively host existing Abaqus \texttt{VUMAT} libraries, since \pkg{MFront}'s \pkg{Abaqus/Explicit} \texttt{VUMAT} interface generates code for \pkg{Abaqus/Explicit} rather than ingesting external subroutines. More recently, \citet{rosenbusch2025integrating} introduced \pkg{fenics-constitutive} to integrate external constitutive models, including Abaqus \texttt{UMAT} subroutines, into FEniCSx. Although a March 2026 update (PR~\#72) added an explicit-dynamics pathway that bypasses tangent-stiffness assembly, the package remains restricted to (at the time of writing) small-strain kinematics and pointwise \texttt{UMAT}-style interfaces. As such, it does not provide co-rotational finite-strain kinematics, \texttt{VUMAT}-compatible quadrature-block (\texttt{NBLOCK}) vectorization, or native bridge-level OpenMP chunking.

Consequently, a clear gap remains in the FEniCSx ecosystem for a lightweight, open-source explicit solid dynamics framework that unifies: 3D finite-strain kinematics, dynamic CFL control, and direct execution of unmodified Abaqus Fortran \texttt{VUMAT} subroutines at parallel scale.

\subsection{Contributions}
\label{sec:contributions}

This work introduces \pkg{dolfinx\_explicit}, a hybrid MPI+OpenMP solver built on \pkg{DOLFINx}. The primary contributions are summarized as follows:

\begin{enumerate}
    \item \textbf{Objective 2D/3D Finite-Strain Explicit Formulation:} A Total Lagrangian central-difference leapfrog solver supporting small-strain (\texttt{NLGEOM=OFF}) and finite-strain (\texttt{NLGEOM=ON}) kinematics on 2D (\texttt{Quad4}) and 3D (\texttt{Hex8}, \texttt{Tet4}) meshes. The formulation combines vectorized polar decomposition ($\F = \R\U$), Green--Naghdi co-rotational strain increments ($\depshat$), first Piola--Kirchhoff stress pull-backs ($\PK = J\sig\F^{-T}$), cell-wise $\bar{\F}$ volumetric projection, linear--quadratic bulk viscosity, and stretch-adaptive CFL time-step control via $\lambda_{\min}(t)$.
    \item \textbf{Model-Agnostic, Persistent-Buffer Fortran \texttt{VUMAT} Bridge:} A lightweight \path{iso_c_binding}\slash\texttt{ctypes} interface that executes standard, ABI-compliant Fortran \texttt{VUMAT} subroutines directly from Python via pre-allocated, Fortran-contiguous workspaces without per-step heap allocations. Generality is demonstrated without modifying the bridge across three nonlinear constitutive models: a rate-dependent $J_2$/Johnson--Cook plasticity model (\texttt{vumat\_jc.f}) and a compressible Neo-Hookean hyperelasticity model (\texttt{vumat\_nh.f}) in 3D structural benchmarks, alongside a rate-dependent Deshpande--Fleck/Peri\'c crushable foam (\texttt{vumat\_df.f}) in the automated verification suite.
    \item \textbf{Hybrid MPI+OpenMP Parallelism via Bridge-Level Chunking:} Native \pkg{DOLFINx} MPI domain decomposition is combined with Abaqus-style \texttt{NBLOCK} sub-block chunking (\texttt{CHUNK=128}) parallelized with OpenMP inside the Fortran wrapper (\texttt{vumat\_pywrap.f90}). Any thread-safe user \texttt{VUMAT} automatically executes multi-threaded at the constitutive layer without requiring OpenMP directives in the Fortran source file.
    \item \textbf{Automated Verification, Benchmarks, and Reproducibility:} A 37-test \texttt{pytest} verification suite covering 2D/3D rigid-body objectivity, analytical elasticity, finite-strain PK1 tractions, plastic dissipation, discrete energy conservation, bit-for-bit OpenMP chunking invariance, and machine-precision MPI-vs.-serial invariance. The solver is further validated across three 3D dynamic benchmarks (Taylor anvil impact against experiments~\citep{wilkins1973impact,johnson1988evaluation} and \pkg{Abaqus/Explicit}~6.25, a large-rotation Neo-Hookean twisting column, and an impulsively loaded clamped Al~6061-T6 beam), alongside reproducible end-to-end MPI strong-scaling sweeps up to $32$ cores and standalone \texttt{VUMAT}-bridge timing evaluations across hybrid MPI+OpenMP configurations and per-rank quadrature workloads.
\end{enumerate}

The remainder of the paper is organized as follows. \Cref{sec:methodology} details the governing equations, finite-strain kinematics, explicit time integration, and the \texttt{VUMAT} bridge architecture. \Cref{sec:results} presents the automated verification suite, experimental validation of 3D Taylor anvil impact, and analytical verification of a clamped beam, and a hyperelastic twisting-column benchmark. For the Taylor problem, both the solution and runtime are additionally compared against \pkg{Abaqus/Explicit}, followed by hybrid parallel scaling studies. Finally, \Cref{sec:conclusions} summarizes the conclusions, current limitations, and directions for future development.

\section{Formulation and Software Architecture}
\label{sec:methodology}

\subsection{Governing Equations and Spatial Discretization}
\label{sec:governing_equations}

Consider a deformable solid occupying an open reference configuration $\Omega_0 \subset \mathbb{R}^d$ ($d \in \{2, 3\}$) with boundary $\partial\Omega_0 = \overline{\Gamma_{0,u} \cup \Gamma_{0,t}}$ ($\Gamma_{0,u} \cap \Gamma_{0,t} = \emptyset$, understood component-wise for mixed boundary conditions) and outward unit normal $\bm{N}$. Under a smooth motion $\bm{x}(\bm{X}, t) = \bm{X} + \bm{u}(\bm{X}, t)$ mapping material points $\bm{X} \in \Omega_0$ to spatial positions $\bm{x} \in \Omega_t$ via the displacement field $\bm{u}(\bm{X}, t)$, the balance of linear momentum in the Total Lagrangian (TL) formulation is~\citep{holzapfel2000nonlinear,belytschko2014nonlinear}
\begin{equation}
\label{eq:tl_momentum}
\rho_0 \ddot{\bm{u}} = \nabla_0 \cdot \bm{P} + \rho_0 \bm{b}_0 \qquad \text{in } \Omega_0 \times (0, T],
\end{equation}
where $\rho_0$ is the reference mass density, $\ddot{\bm{u}} = \partial^2 \bm{u}/\partial t^2$ is the material acceleration, $\bm{P} = J\bm{\sigma}\bm{F}^{-\mathrm{T}}$ is the first Piola--Kirchhoff (PK1) stress tensor (with deformation gradient $\bm{F} = \bm{I} + \nabla_0 \bm{u}$, Jacobian $J = \det\bm{F} > 0$, and Cauchy stress $\bm{\sigma}$), $\nabla_0 \cdot (\cdot)$ denotes the row-wise material divergence with $(\nabla_0 \cdot \bm{P})_i = \partial P_{iJ}/\partial X_J$, and $\bm{b}_0$ is the body force per unit mass. Supplemented by a constitutive relation for $\bm{P}$, equation~\eqref{eq:tl_momentum} is subject to Dirichlet and Neumann boundary conditions,
\begin{equation}
\label{eq:tl_bc}
\bm{u} = \bar{\bm{u}} \quad \text{on } \Gamma_{0,u} \times (0, T], \qquad \bm{P}\bm{N} = \bar{\bm{t}}_0 \quad \text{on } \Gamma_{0,t} \times (0, T],
\end{equation}
where $\bar{\bm{u}}$ is the prescribed displacement and $\bar{\bm{t}}_0$ is the prescribed nominal traction (force per unit reference area), together with initial conditions $\bm{u}(\bm{X}, 0) = \bm{u}_0(\bm{X})$ and $\dot{\bm{u}}(\bm{X}, 0) = \bm{v}_0(\bm{X})$ in $\Omega_0$. In the geometrically linear (small-displacement-gradient) limit ($\|\nabla_0 \bm{u}\| \ll 1$, corresponding to \texttt{NLGEOM=OFF}), both strains and rotations are infinitesimal, the reference and current configurations coincide to first order ($\bm{F} \approx \bm{I}$), and $\bm{P}$ reduces to $\bm{\sigma}$.

Let $\mathcal{V}(t) = \{\bm{w} \in [H^1(\Omega_0)]^d : \bm{w} = \bar{\bm{u}}(\cdot, t) \text{ on } \Gamma_{0,u}\}$ and $\mathcal{V}_0 = \{\bm{w} \in [H^1(\Omega_0)]^d : \bm{w} = \bm{0} \text{ on } \Gamma_{0,u}\}$ denote the trial and test spaces, respectively. Taking the inner product of equation~\eqref{eq:tl_momentum} with an admissible virtual displacement $\delta\bm{u} \in \mathcal{V}_0$, integrating over $\Omega_0$, and applying the divergence theorem yields the Total Lagrangian weak form: for each $t \in (0, T]$, find $\bm{u}(\cdot, t) \in \mathcal{V}(t)$ such that
\begin{equation}
\label{eq:weak_form}
\int_{\Omega_0} \rho_0 \ddot{\bm{u}} \cdot \delta\bm{u}\,\mathrm{d}V_0 + \int_{\Omega_0} \bm{P} : \nabla_0 \delta\bm{u}\,\mathrm{d}V_0 = \int_{\Omega_0} \rho_0 \bm{b}_0 \cdot \delta\bm{u}\,\mathrm{d}V_0 + \int_{\Gamma_{0,t}} \bar{\bm{t}}_0 \cdot \delta\bm{u}\,\mathrm{d}S_0 \qquad \forall \delta\bm{u} \in \mathcal{V}_0,
\end{equation}
where $(\nabla_0 \delta\bm{u})_{iJ} = \partial \delta u_i/\partial X_J$ and $\bm{P} : \nabla_0 \delta\bm{u} = P_{iJ}(\nabla_0 \delta\bm{u})_{iJ}$.

Discretizing $\Omega_0$ with isoparametric linear Lagrange finite elements ($Q_1$ Quad4 in 2D; $Q_1$ Hex8 or $P_1$ Tet4 in 3D) in \texttt{DOLFINx} using global vector basis functions $\{\bm{\phi}_i\}_{i=1}^{N_{\mathrm{dof}}}$ yields a Galerkin semi-discrete system with consistent mass matrix $M_{ij} = \int_{\Omega_0} \rho_0 \bm{\phi}_i \cdot \bm{\phi}_j\,\mathrm{d}V_0$. To avoid solving a coupled linear system at every time step, $\mathbf{M}$ is replaced by the diagonal lumped mass matrix $\mathbf{M}_L$, giving the semi-discrete equations of motion on the unconstrained degrees of freedom (with Dirichlet conditions enforced strongly on $\Gamma_{0,u}$):
\begin{equation}
\label{eq:semidiscrete}
\mathbf{M}_L \ddot{\mathbf{u}}(t) = \mathbf{f}_{\mathrm{ext}}(t) - \mathbf{f}_{\mathrm{int}}(t),
\end{equation}
where $\mathbf{u}(t) \in \mathbb{R}^{N_{\mathrm{dof}}}$ is the global nodal displacement vector, $\mathbf{f}_{\mathrm{ext}}(t)$ is the assembled external force vector, and $\mathbf{f}_{\mathrm{int}}(t)$ is the history-dependent internal force vector assembled via numerical quadrature over each element in $\Omega_0$ (tensor-product Gauss--Legendre quadrature for $Q_1$ elements and symmetric simplex Gauss quadrature for $P_1$ elements) using the PK1 stress $\bm{P}$ updated at each integration point by the constitutive kernel. The lumped mass matrix is defined by row-sum lumping~\citep{belytschko2014nonlinear},
\begin{equation}
\label{eq:lumped_mass}
(\mathbf{M}_L)_{ij} = \delta_{ij} \sum_{k=1}^{N_{\mathrm{dof}}} M_{ik},
\end{equation}
where $\delta_{ij}$ is the Kronecker delta. By the Lagrange partition-of-unity property, the strictly positive diagonal entries for $Q_1$ and $P_1$ elements are assembled directly as a distributed \pkg{PETSc} vector $\int_{\Omega_0} \rho_0 \psi_A\,\mathrm{d}V_0$ (for scalar nodal basis functions $\psi_A$) during initialization without explicitly forming $\mathbf{M}$, enabling $O(N_{\mathrm{dof}})$ nodal acceleration updates.

\paragraph{Discrete Energy Balance.}
At output step $n$ (time $t^n$), global energy balance is monitored through the discrete kinetic energy $\mathrm{KE}^n$, total internal energy $\mathrm{IE}^n$, and dissipated inelastic energy $\mathrm{PD}^n$, evaluated globally across MPI partitions as
\begin{equation}
\label{eq:energy_balance}
\resizebox{0.89\linewidth}{!}{$\displaystyle
\mathrm{KE}^n = \frac{1}{2}(\dot{\mathbf{u}}^n)^{\mathrm{T}} \mathbf{M}_L \dot{\mathbf{u}}^n, \quad
\mathrm{IE}^n = \sum_{e=1}^{N_{\mathrm{el}}} V_{0,e}\!\left(\frac{1}{n_{\mathrm{qp}}}\sum_{q=1}^{n_{\mathrm{qp}}} \rho_0\, e_{\mathrm{int},eq}^n\right), \quad
\mathrm{PD}^n = \sum_{e=1}^{N_{\mathrm{el}}} V_{0,e}\!\left(\frac{1}{n_{\mathrm{qp}}}\sum_{q=1}^{n_{\mathrm{qp}}} \rho_0\, e_{\mathrm{inel},eq}^n\right),
$}
\end{equation}
where $\dot{\mathbf{u}}^n$ is the integer-step nodal velocity synchronized to $t^n$ from the staggered central-difference velocity~\citep{belytschko2014nonlinear}, $N_{\mathrm{el}}$ is the number of mesh cells, $V_{0,e} = \int_{\Omega_{0,e}}\mathrm{d}V_0$ is the reference volume of cell $e$, and $n_{\mathrm{qp}}$ is the number of integration points per cell. \footnote{\label{fn:quad_mean}For any quadrature-point field $g_{eq}$, the equal-weight cell mean $V_{0,e}\,\frac{1}{n_{\mathrm{qp}}}\sum_{q=1}^{n_{\mathrm{qp}}} g_{eq}$ (used for $\mathrm{IE}^n$ and $\mathrm{PD}^n$) and the cell-averaged Jacobian $\bar{J}_e = \frac{1}{n_{\mathrm{qp}}}\sum_{q=1}^{n_{\mathrm{qp}}} J_{eq}$ (used in the $\bar{\mathbf{F}}$ projection~\eqref{eq:fbar}) coincide with the quadrature approximations of $\int_{\Omega_{0,e}} g\,\mathrm{d}V_0$ and $V_{0,e}^{-1}\int_{\Omega_{0,e}} J\,\mathrm{d}V_0$ whenever $w_q\,j_{eq}=V_{0,e}/n_{\mathrm{qp}}$ for all $q$, with $j_{eq}=\det(\partial\boldsymbol{X}/\partial\boldsymbol{\xi})|_{eq}$ the mapping Jacobian. This holds identically for equal-weight rules on affine cells, i.e.\ straight-sided $P_1$ simplices (1-point and degree-2 rules) and parallelogram/parallelepiped $Q_1$ cells (degree~2 Gauss)~\citep{hughes2000finite}. On non-affine (distorted $Q_1$) cells, $j_{eq}$ varies across integration points and the unweighted mean is an approximation: it is exact for cell-constant fields, and otherwise its error scales with the within-cell variation of $j_{eq}$ and $g_{eq}$. Weak-form internal-force assembly ($\mathbf{f}_{\mathrm{int}}$) is unaffected, as \pkg{UFL}/\pkg{DOLFINx} integrates it with exact mapping-Jacobian weights; mapping-Jacobian-weighted averaging for diagnostics and $\bar{J}_e$ is left for future work.}
The quantities $e_{\mathrm{int},eq}^n$ (\texttt{enerInternNew}) and $e_{\mathrm{inel},eq}^n$ (\texttt{enerInelasNew}) are the specific internal and inelastic energies per unit mass returned by the \texttt{VUMAT} kernel using the current midpoint density $\rho_{\mathrm{mid}} = \rho_0/J_{\mathrm{mid}}$, so that weighting by $\rho_0 V_{0,e}$ preserves exact mass conservation ($\rho_0\,\mathrm{d}V_0 = \rho\,\mathrm{d}V$)~\citep{holzapfel2000nonlinear}. Following the Abaqus \texttt{VUMAT} convention, $e_{\mathrm{int}}$ accumulates the total specific stress work---combining recoverable elastic strain energy and inelastic dissipation---while $e_{\mathrm{inel}}$ tracks the inelastic contribution alone (so $\mathrm{IE} = \mathrm{SE} + \mathrm{PD}$). For an undamped, externally unloaded system without bulk viscosity, $\mathrm{KE}^n + \mathrm{IE}^n = \mathrm{KE}_0 + \mathrm{IE}_0$ (reducing to $\mathrm{KE}_0$ when $\mathrm{IE}_0 = 0$) is preserved up to bounded $O(\Delta t^2)$ discretization errors for smooth constant-step elastic motion, with additional small discrepancies introduced by adaptive CFL time stepping, inelastic constitutive integration, or non-affine cell averaging; under applied external loading, total energy is checked against the trapezoidal external work $W_{\mathrm{ext}}^n$.

\subsection{Finite-Strain Kinematics and Co-Rotational Stress Update}
\label{sec:kinematics}

To interface a Total Lagrangian finite element assembly with Abaqus-compatible \texttt{VUMAT} subroutines (which expect co-rotational strain increments and return co-rotational Cauchy stresses) \pkg{dolfinx\_explicit} implements an incrementally objective co-rotational kinematic pipeline using the Green--Naghdi frame by default (matching Abaqus/Explicit's native \texttt{VUMAT} convention), with an optional Jaumann spin-frame formulation~\citep{hughes1980finite,belytschko2014nonlinear,holzapfel2000nonlinear}.

\paragraph{Deformation Gradient and $\bar{\F}$ Projection.}
At each quadrature point and time level $t_n$, the deformation gradient in $\mathbb{R}^{d\times d}$ ($d \in \{2,3\}$) is evaluated from the nodal displacement field as
\begin{equation}
    \F_n = \bm{I} + \nabla_0 \bm{u}_n, \qquad J_n = \det(\F_n) > 0.
    \label{eq:def_grad}
\end{equation}
For nearly incompressible $J_2$ plasticity on low-order fully integrated elements (\texttt{Quad4}, \texttt{Hex8}), standard displacement formulations suffer from volumetric locking. When enabled, \pkg{dolfinx\_explicit} applies the multiplicative $\bar{\F}$ volumetric projection of~\citet{desouzaneto1996design} on $\mathbb{R}^{d\times d}$, replacing the local volumetric part of $\F$ with the cell-averaged deformation Jacobian $\bar{J}_e = \frac{1}{n_{\mathrm{qp}}}\sum_{q=1}^{n_{\mathrm{qp}}} J_{eq}$ (see Footnote~\ref{fn:quad_mean}):
\begin{equation}
    \bar{\F} = \left(\frac{\bar{J}_e}{J}\right)^{1/d} \F, \qquad \det(\bar{\F}) = \bar{J}_e.
    \label{eq:fbar}
\end{equation}
For 2D plane-strain problems, the active $2\times 2$ deformation gradient (either $\F$ or $\bar{\F}$) is embedded into $\mathbb{R}^{3\times 3}$ via $F_{33} = 1$ and $F_{i3} = F_{3i} = 0$ ($i \in \{1,2\}$), preserving out-of-plane unit stretch. In the kinematic and constitutive updates below, $\F \in \mathbb{R}^{3\times 3}$ denotes this active deformation gradient, whereas the PK1 pull-back in~\eqref{eq:pk1_pullback} always uses the unprojected deformation gradient $\F_{n+1}$ and Jacobian $J_{n+1}$ of~\eqref{eq:def_grad}.

\paragraph{Polar Decomposition and Co-Rotational Strain Increment.}
At both $t_n$ and $t_{n+1}$, $\F$ is factored into a proper orthogonal rotation tensor $\R \in SO(3)$ and a symmetric positive-definite right stretch tensor $\U$,
\begin{equation}
    \F = \R \U, \qquad \R^T\R = \bm{I}, \qquad \det(\R) = 1,
    \label{eq:polar_decomp}
\end{equation}
computed via closed-form planar rotation angle relations in 2D and batched singular value decomposition (with $\det(\R) = +1$ enforcement) in 3D. In the default Green--Naghdi formulation~\citep{hughes1980finite}, the midpoint deformation gradient $\F_{n+1/2} = \frac{1}{2}(\F_n + \F_{n+1})$ and increment $\Delta\F = \F_{n+1} - \F_n$ define the spatial velocity-gradient increment $\Delta\bm{l} = \Delta\F\,\F_{n+1/2}^{-1}$ and its symmetric part $\Delta\bm{d} = \frac{1}{2}(\Delta\bm{l} + \Delta\bm{l}^T)$. Rotating $\Delta\bm{d}$ into the unrotated configuration at $t_{n+1/2}$ via $\R_{n+1/2}$ (from the polar decomposition of $\F_{n+1/2}$) yields the Green--Naghdi strain increment
\begin{equation}
    \depshat = \R_{n+1/2}^T \, \Delta\bm{d} \, \R_{n+1/2}.
    \label{eq:corot_strain_inc}
\end{equation}
Under any pure rigid-body rotation $\F_{n+1} = \bm{Q}\F_n$ ($\bm{Q} \in SO(3)$, $|\Delta\theta| < \pi$), $\Delta\bm{l} = 2(\bm{Q}-\bm{I})(\bm{Q}+\bm{I})^{-1}$ is identically skew-symmetric, so $\Delta\bm{d}$ and $\depshat$ vanish to machine precision; under general superimposed rigid motions, the update is second-order incrementally objective~\citep{hughes1980finite,belytschko2014nonlinear}. When the optional Jaumann rate is selected, $\Delta\bm{l} = \Delta\F\,\F_n^{-1}$ is split into $\Delta\bm{d}$ and spin increment $\Delta\bm{w} = \frac{1}{2}(\Delta\bm{l} - \Delta\bm{l}^T)$, the accumulated spin frame $\bm{Q}_{n+1} = \Delta\R_J \bm{Q}_n$ is advanced via the midpoint Cayley transform $\Delta\R_J = (\bm{I} - \frac{1}{2}\Delta\bm{w})^{-1}(\bm{I} + \frac{1}{2}\Delta\bm{w})$, and $\Delta\bm{d}$ is rotated by $\bm{Q}_{n+1/2} = \frac{1}{2}(\bm{Q}_n + \bm{Q}_{n+1})$ (orthogonal up to $O(\Delta\theta^2)$ for small explicit increments, while $\bm{Q}_{n+1} \in SO(3)$ remains strictly orthogonal). The symmetric increment $\depshat$ is packed into Abaqus Voigt order $[\Delta\hat{\varepsilon}_{11}, \Delta\hat{\varepsilon}_{22}, \Delta\hat{\varepsilon}_{33}, \Delta\hat{\varepsilon}_{12}, \Delta\hat{\varepsilon}_{23}, \Delta\hat{\varepsilon}_{31}]^T$ (with tensorial shear components) and passed to the \texttt{VUMAT} kernel alongside the packed deformation gradients ($\F_n, \F_{n+1}$), right stretches ($\U_n, \U_{n+1}$), and midpoint density $\rho_{\mathrm{mid}} = \rho_0 / J_{\mathrm{mid}}$.

\paragraph{Stress Push-Forward and PK1 Pull-Back.}
Given the updated co-rotational Cauchy stress $\sighat_{n+1}$ returned by the \texttt{VUMAT} (augmented by the optional bulk-viscosity stress $p_{\mathrm{bv}}\bm{I}$ of~\cref{eq:bulk_viscosity}), the spatial Cauchy stress is recovered by the orthogonal push-forward
\begin{equation}
    \sig_{n+1} = \R_{n+1} \, \sighat_{n+1} \, \R_{n+1}^T
    \label{eq:stress_pushforward}
\end{equation}
(with $\R_{n+1}$ replaced by $\bm{Q}_{n+1}$ under the Jaumann rate) and pulled back to the reference configuration using the unprojected deformation gradient $\F_{n+1}$ and Jacobian $J_{n+1}$ of~\eqref{eq:def_grad} to obtain the first Piola--Kirchhoff stress required by the Total Lagrangian weak form of equation~\eqref{eq:weak_form}:
\begin{equation}
    \PK_{n+1} = J_{n+1} \, \sig_{n+1} \, \F_{n+1}^{-T}.
    \label{eq:pk1_pullback}
\end{equation}
When $\bar{\F}$ projection is enabled, $\bar{\F}_{n+1}$ enters only the constitutive stress evaluation $\sig_{n+1}$, while~\eqref{eq:pk1_pullback} retains the unprojected geometry $(\F_{n+1}, J_{n+1})$ to preserve spatial-to-reference virtual-work equivalence via Nanson's formula~\citep{desouzaneto1996design}.

Simultaneously, the minimum principal stretch across all locally owned quadrature points,
\begin{equation}
    \lambda_{\min}(t_{n+1}) = \min_{\mathrm{qp}} \lambda_{\min}(\U_{n+1}),
    \label{eq:lambda_min}
\end{equation}
is extracted from the $d\times d$ right stretch tensor $\U_{n+1}$ (analytically in 2D and via symmetric eigendecomposition in 3D) and reduced across MPI ranks to scale the explicit CFL time increment of equation~\eqref{eq:dynamic_cfl} under severe compression.

\subsection{Explicit Time Integration, Dynamic CFL Control, and Bulk Viscosity}
\label{sec:time_integration}

\begin{figure}[!tbp]
  \centering
  \includegraphics[width=0.8\textwidth]{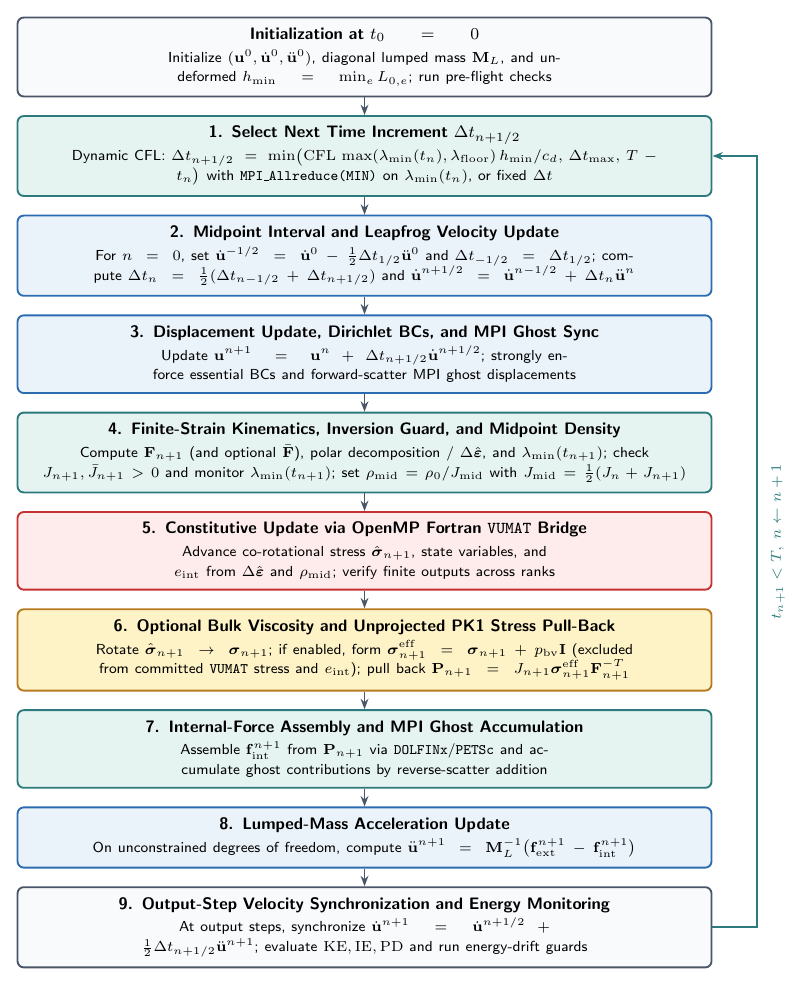}
  \caption{Per-step finite-strain explicit central-difference algorithm in \pkg{dolfinx\_explicit}, from stretch-adaptive CFL (or fixed) time-step selection and leapfrog velocity/displacement updates through optional $\bar{\F}$-kinematics, Fortran \texttt{VUMAT} stress integration, optional bulk viscosity, unprojected PK1 pull-back, \pkg{PETSc} internal-force assembly, lumped-mass acceleration update, and output-step energy monitoring.}
  \label{fig:explicit_step}
\end{figure}

The semi-discrete equations of motion~\eqref{eq:semidiscrete} are integrated in time using the variable-step central-difference (leapfrog) scheme~\citep{belytschko2014nonlinear}. Adopting midpoint-centered indexing where $\Delta t_{n-1/2} = t_n - t_{n-1}$ and $\Delta t_{n+1/2} = t_{n+1} - t_n$ denote the time increments over $[t_{n-1}, t_n]$ and $[t_n, t_{n+1}]$, respectively, the state $(\mathbf{u}^n, \dot{\mathbf{u}}^{n-1/2}, \ddot{\mathbf{u}}^n)$ is advanced to $t_{n+1} = t_n + \Delta t_{n+1/2}$ via
\begin{align}
    \Delta t_n &= \frac{1}{2}\left(\Delta t_{n-1/2} + \Delta t_{n+1/2}\right), \label{eq:dt_mid} \\
    \dot{\mathbf{u}}^{n+1/2} &= \dot{\mathbf{u}}^{n-1/2} + \Delta t_n\,\ddot{\mathbf{u}}^n, \label{eq:vel_update} \\
    \mathbf{u}^{n+1} &= \mathbf{u}^n + \Delta t_{n+1/2}\,\dot{\mathbf{u}}^{n+1/2}, \label{eq:disp_update}
\end{align}
where $\Delta t_n = t_{n+1/2} - t_{n-1/2}$ spans the staggered velocity interval $[t_{n-1/2}, t_{n+1/2}]$ centered at $t_n$. Essential (Dirichlet) boundary conditions are strongly enforced on constrained nodal degrees of freedom, and MPI ghost displacements are synchronized prior to evaluating the deformation gradient $\F_{n+1}$, advancing the constitutive state through the \texttt{VUMAT} bridge, and assembling the internal force vector $\mathbf{f}_{\mathrm{int}}^{n+1}$ (with reverse-scatter ghost accumulation). Because the lumped mass matrix $\mathbf{M}_L$ is diagonal, the new nodal acceleration on unconstrained degrees of freedom is obtained in $O(N_{\mathrm{dof}})$ operations without linear solves:
\begin{equation}
    \ddot{\mathbf{u}}^{n+1} = \mathbf{M}_L^{-1}\left(\mathbf{f}_{\mathrm{ext}}^{n+1} - \mathbf{f}_{\mathrm{int}}^{n+1}\right).
    \label{eq:acc_update}
\end{equation}
At $t_0 = 0$, setting $\Delta t_{-1/2} = \Delta t_{1/2}$ (so $\Delta t_0 = \Delta t_{1/2}$) and initializing $\dot{\mathbf{u}}^{-1/2} = \dot{\mathbf{u}}^0 - \frac{1}{2}\Delta t_{1/2}\,\ddot{\mathbf{u}}^0$ (reducing to $\dot{\mathbf{u}}^{1/2} = \dot{\mathbf{u}}^0$ for initially unstressed, externally unloaded bodies with $\ddot{\mathbf{u}}^0 = \mathbf{0}$) preserves second-order accuracy from the first increment. At output steps, the integer-step velocity used in the kinetic energy~\eqref{eq:energy_balance} is synchronized to $t_{n+1}$ to $O(\Delta t^2)$ accuracy via
\begin{equation}
    \dot{\mathbf{u}}^{n+1} = \dot{\mathbf{u}}^{n+1/2} + \frac{1}{2}\Delta t_{n+1/2}\,\ddot{\mathbf{u}}^{n+1},
    \label{eq:vel_sync}
\end{equation}
which is algebraically equivalent to variable-step linear interpolation between $\dot{\mathbf{u}}^{n+1/2}$ and $\dot{\mathbf{u}}^{n+3/2}$~\citep{belytschko2014nonlinear}. \Cref{fig:explicit_step} summarizes the per-step finite-strain integration cycle, including MPI synchronization, $\bar{\F}$-kinematics, \texttt{VUMAT} stress integration, optional bulk viscosity, and discrete energy monitoring.

\paragraph{Dynamic CFL Stability Control.}
Explicit central-difference integration is conditionally stable~\citep{belytschko2014nonlinear}. Using the reference dilatational wave speed
\begin{equation}
    c_d = \sqrt{\frac{E(1 - \nu)}{\rho_0 (1 + \nu)(1 - 2\nu)}}
    \label{eq:wave_speed}
\end{equation}
and the undeformed minimum characteristic length $h_{\min} = \min_e L_{0,e}$ computed once at startup, \pkg{dolfinx\_explicit} scales the finite-strain time increment via the global minimum principal stretch $\lambda_{\min}(t_n)$ from \cref{eq:lambda_min}:
\begin{equation}
    \Delta t_{n+1/2} = \min\!\left(\mathrm{CFL}\,\frac{\max(\lambda_{\min}(t_n),\,\lambda_{\mathrm{floor}})\,h_{\min}}{c_d},\;\Delta t_{\max},\;T - t_n\right).
    \label{eq:dynamic_cfl}
\end{equation}
Here $\mathrm{CFL} \in (0, 1)$ is a user safety factor (typically $0.5\text{--}0.8$), $\lambda_{\mathrm{floor}} = 0.1$ prevents vanishing increments prior to inversion aborts, $\Delta t_{\max}$ is an optional ceiling, and $T - t_n$ terminates integration exactly at $T$; users may alternatively prescribe a fixed $\Delta t$. The global product $\lambda_{\min}(t_n)\,h_{\min}$ conservatively bounds $\min_e(\lambda_{\min,e} L_{0,e})$, and a single \texttt{MPI\_Allreduce(MIN)} call synchronizes $\lambda_{\min}(t_n)$ across ranks so every partition shares the same $\Delta t_{n+1/2}$. To prevent step inflation on anisotropic meshes, $L_{0,e}$ uses topology-specific metrics: $A_{0,e}/\max_g \ell_g$ on 2D quadrilaterals, $V_{0,e}/\max_f A_f$ on 3D hexahedra, and $\min(3V_{0,e}/\max_f A_f,\,6V_{0,e}/\sum_f A_f)$ on 3D tetrahedra.

Under finite volumetric strain, the density passed to the \texttt{VUMAT} kernel is updated at the step midpoint as $\rho_{\mathrm{mid}} = \rho_0 / J_{\mathrm{mid}}$, with $J_{\mathrm{mid}} = \frac{1}{2}(J_n + J_{n+1})$, matching the \pkg{Abaqus/Explicit} convention. Pre-flight checks verify material admissibility ($E, \rho_0 > 0$, $-1 < \nu < 0.5$), finite \texttt{VUMAT} parameters, and strictly positive lumped masses across ranks. Lightweight runtime guardrails further monitor element inversion ($J, \bar{J} > 0$), severe compression ($\lambda_{\min}$), and stress/energy finiteness across MPI partitions.

\paragraph{Bulk Viscosity.}
In finite-strain mode, \pkg{dolfinx\_explicit} provides optional \pkg{Abaqus/Explicit}-style linear--quadratic bulk viscosity~\citep{vonneumann1950method,belytschko2014nonlinear}. When enabled, a tension-positive artificial viscous hydrostatic stress $p_{\mathrm{bv}}$ (negative in compression, opposite in sign to the compression-positive hydrostatic pressure $p = -\tfrac{1}{3}\operatorname{tr}\boldsymbol{\sigma}$) is added to the Cauchy stress ($\boldsymbol{\sigma}^{\mathrm{eff}} = \boldsymbol{\sigma} + p_{\mathrm{bv}}\boldsymbol{I}$, invariant under orthogonal rotations):
\begin{equation}
    p_{\mathrm{bv}} = b_1 \rho_{\mathrm{mid}} c_d L_e \dot{\varepsilon}_{\mathrm{vol}} - \left(b_2 L_e\right)^2 \rho_{\mathrm{mid}} \min\!\left(0,\,\dot{\varepsilon}_{\mathrm{vol}}\right)^2,
    \label{eq:bulk_viscosity}
\end{equation}
where $\dot{\varepsilon}_{\mathrm{vol}} = \operatorname{tr}(\depshat)/\Delta t_{n+1/2}$ is the volumetric strain rate, $L_e = L_{0,e}\,J^{1/d}$ ($d \in \{2,3\}$) is the volumetrically scaled element length, and defaults are $b_1 = 0.06$ and $b_2 = 1.2$. Following \pkg{Abaqus/Explicit}, $p_{\mathrm{bv}}$ enters only the PK1 pull-back for $\mathbf{f}_{\mathrm{int}}$. It is excluded from the committed \texttt{VUMAT} stress history and specific internal energy $e_{\mathrm{int}}$, leaving constitutive yield evolution unperturbed. When active, bulk-viscosity dissipation accounts for the corresponding decrease in $\mathrm{KE} + \mathrm{IE}$ and modestly tightens the critical explicit step size.

\subsection{Persistent-Buffer \texttt{VUMAT} Bridge and Hybrid MPI+OpenMP Execution}
\label{sec:vumat_bridge}

\begin{figure}[!htbp]
  \centering
  \includegraphics[width=\textwidth]{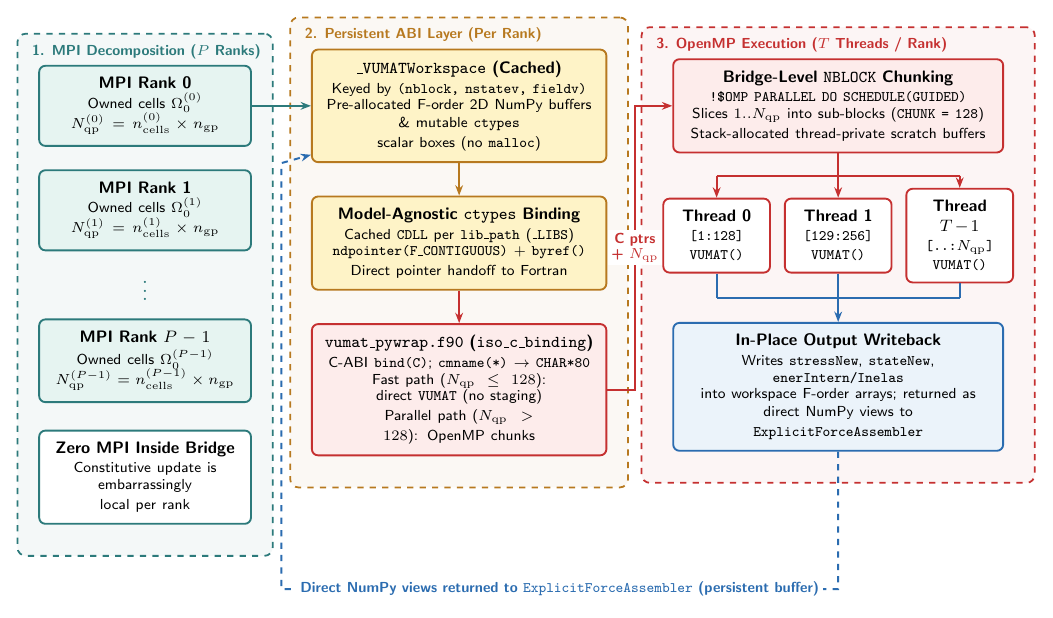}
  \caption{Detailed architecture of the \pkg{dolfinx\_explicit} \texttt{VUMAT} bridge and hybrid MPI+OpenMP execution model: (1)~per-rank local quadrature ownership under MPI, (2)~cached Fortran-ordered \texttt{\_VUMATWorkspace} buffers and \texttt{ctypes}/\texttt{iso\_c\_binding} pointer handoff, and (3)~bridge-level OpenMP \texttt{NBLOCK} chunking (\texttt{CHUNK = 128}, \texttt{SCHEDULE(GUIDED)}) with stack-allocated thread-private sub-block staging and in-place output writeback.}
  \label{fig:vumat_bridge_hybrid}
\end{figure}

In explicit finite element dynamics, the CFL stability limit typically requires $10^3$ to $10^5$ increments per simulation~\citep{belytschko2014nonlinear}, making per-step Python--Fortran marshalling overhead and non-parallelized constitutive evaluation primary performance bottlenecks. \pkg{dolfinx\_explicit} executes unmodified, ABI-compliant Fortran \texttt{VUMAT} subroutines~\citep{abaqus2022} directly inside \pkg{DOLFINx} via a two-layer bridge: a thin Fortran~2003 \texttt{iso\_c\_binding} wrapper (\texttt{vumat\_pywrap.f90}) and a persistent Python \texttt{ctypes} driver (\texttt{vumat\_wrapper.py}). \Cref{fig:vumat_bridge_hybrid} illustrates the end-to-end memory layout, C-ABI pointer handoff, and hybrid MPI+OpenMP execution across ranks and threads.

\paragraph{Model-Agnostic ABI Binding.}
Using the Fortran~2003 \texttt{iso\_c\_binding} intrinsic module~\citep{metcalf2018}, \texttt{vumat\_pywrap.f90} exposes a C-compatible entry point that accepts a null-terminated \texttt{c\_char} array from Python and converts it into a space-padded 80-character Fortran string (\texttt{CHARACTER*80 CMNAME}) before invoking the standard Abaqus \texttt{VUMAT} signature. On the Python side, the \texttt{VUMATMaterialModel} class stores a contiguous \texttt{PROPS} vector, the state-variable count \texttt{nstatev}, \texttt{cmname}, and spatial dimension \texttt{ndim}; model-specific parameter packings (such as \texttt{from\_johnson\_cook}, \texttt{from\_neo\_hookean}, and \texttt{from\_deshpande\_fleck}) are isolated as convenience factory constructors. Shared libraries are compiled with \texttt{gfortran -O3 -fopenmp -fPIC -shared -ffixed-line-length-none -fdefault-real-8 -fdefault-double-8} to match Abaqus/Explicit's double-precision (\texttt{double=both}) ABI.

\paragraph{Persistent Buffer Management and Pointer Handoff.}
NumPy arrays default to C-contiguous (row-major) memory ordering~\citep{harris2020}, whereas Abaqus \texttt{VUMAT} kernels expect column-major (Fortran-contiguous) arrays with \texttt{nblock} as the leading dimension (e.g., \texttt{stressOld(nblock, ndir+nshr)}, \texttt{stateOld(nblock, nstatev)}). Re-allocating and transposing arrays at every increment introduces thousands of short-lived heap allocations and garbage-collection stalls. To eliminate per-step allocation overhead, \texttt{vumat\_wrapper.py} pre-allocates all input/output scratch arrays and \texttt{ctypes} scalar descriptors once inside a persistent \texttt{\_VUMATWorkspace} object, cached by the tuple \texttt{(nblock, nstatev, fieldv)}. On each step, inputs are copied in place (via \texttt{np.copyto} and 6-component padding when 2D 4-component inputs are supplied) into persistent \texttt{order='F'} buffers and passed by pointer via \texttt{ctypes} (\texttt{ndpointer} with \texttt{F\_CONTIGUOUS} flags and \texttt{byref} scalars), while the compiled Fortran kernel writes \texttt{stressNew}, \texttt{stateNew}, \texttt{enerInternNew}, and \texttt{enerInelasNew} directly into the persistent workspace output buffers.

\paragraph{Hybrid MPI+OpenMP Parallelism via Bridge-Level Chunking.}
Spatial parallelism is handled natively by \pkg{DOLFINx} via MPI domain decomposition, assigning each rank a disjoint subset of cells and $N_{\text{qp}}^{\text{loc}}$ local quadrature points. Within each rank, constitutive updates across integration points are independent and parallelized inside \texttt{vumat\_pywrap.f90} using Abaqus-style \texttt{NBLOCK} sub-block chunking:
\begin{itemize}
    \item For small blocks ($N_{\text{qp}}^{\text{loc}} \le 128$), \texttt{vumat\_pywrap.f90} invokes \texttt{VUMAT} directly on the rank's persistent buffers without extra sub-block staging copies.
    \item For larger blocks ($N_{\text{qp}}^{\text{loc}} > 128$), the local quadrature points are partitioned into sub-blocks of up to $N_{\text{chunk}} = 128$ points (plus any remainder block), each copied into stack-allocated, contiguous, thread-private working arrays before calling \texttt{VUMAT} and writing outputs back to the workspace slices.
    \item An \texttt{!\$OMP PARALLEL DO} loop with guided scheduling (\texttt{SCHEDULE(GUIDED)}) distributes sub-blocks across OpenMP threads, invoking the user's \texttt{VUMAT} on each slice~\citep{chapman2008}.
\end{itemize}
In dynamic elastoplastic wave propagation, integration points ahead of the plastic wavefront remain elastic and exit in a single pass, whereas points behind the front execute iterative return-mapping steps; guided scheduling dynamically balances this irregular load with minimal overhead. Because chunking is handled at the bridge layer, any thread-safe user \texttt{VUMAT} (free of mutable \texttt{SAVE} variables or in-loop I/O) executes in parallel across threads without OpenMP directives in the constitutive source file, while preserving invariance with respect to single-point evaluation (\Cref{sec:verification}).

\paragraph{Thread Safety and Legacy \texttt{VUMAT} Subroutines.}
Because the Fortran wrapper (\path{vumat_pywrap.f90}) invokes the user's \texttt{VUMAT} concurrently across OpenMP threads when $N_{\text{qp}}^{\text{loc}} > N_{\text{chunk}}$, constitutive routines must be reentrant across integration points and threads.  Legacy subroutines that rely on mutable \texttt{SAVE} state, shared module/common buffers, or non-thread-safe I/O can experience race conditions or data corruption under multi-threaded execution. Users adapting such legacy routines can either refactor mutable state into solution-dependent state variables (\texttt{stateNew}/\texttt{stateOld}) or set \texttt{OMP\_NUM\_THREADS=1} per MPI rank so that parallelism is driven solely across MPI domains while each rank evaluates its local block sequentially.

\subsection{Software Interface and Minimum Working Example}
\label{sec:software_interface}

\begin{figure}[!htbp]
  \centering
  \includegraphics[width=\textwidth]{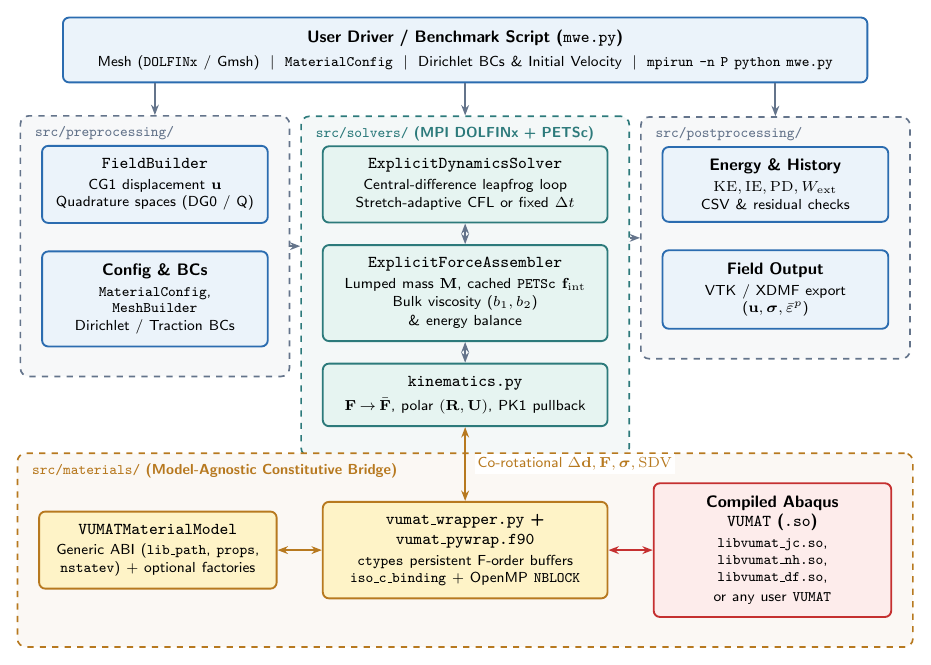}
  \caption{Modular software architecture of \pkg{dolfinx\_explicit}, illustrating the separation between user-level problem definition, preprocessing, the MPI-parallel \pkg{DOLFINx}/PETSc explicit solver, postprocessing, and the model-agnostic Fortran \texttt{VUMAT} constitutive bridge.}
  \label{fig:architecture}
\end{figure}

\Cref{fig:architecture} illustrates the modular software architecture of \pkg{dolfinx\_explicit}, separating mesh and field setup (\texttt{src/preprocessing/}), the MPI-parallel explicit solver (\texttt{src/solvers/}), diagnostics and VTK/XDMF output (\texttt{src/postprocessing/}), and the model-agnostic Fortran constitutive bridge (\texttt{src/materials/}). To expose the finite-strain kinematics (\Cref{sec:kinematics}), explicit time-integration loop (\Cref{sec:time_integration}), and persistent-buffer \texttt{VUMAT} bridge (\Cref{sec:vumat_bridge}) through a concise user interface, \pkg{dolfinx\_explicit} provides a high-level Python driver, \texttt{ExplicitDynamicsSolver} (\texttt{src/solvers/explicit\_driver.py}), built on top of the internal force-assembly layer (\texttt{ExplicitForceAssembler}). \Cref{lst:mwe} presents a complete, self-contained 3D finite-strain impact simulation of an adiabatic OFHC Copper bar.

\begin{lstlisting}[
  float=!htbp,
  language=Python,
  mathescape=true,
  basicstyle=\ttfamily\footnotesize,
  columns=fullflexible,
  keepspaces=true,
  showstringspaces=false,
  keywordstyle=\color{blue!70!black}\bfseries,
  commentstyle=\color{green!45!black}\itshape,
  stringstyle=\color{red!60!black},
  numbers=left,
  numberstyle=\tiny\color{gray},
  numbersep=6pt,
  frame=single,
  breaklines=false,
  caption={Minimum working example (\texttt{mwe.py}) demonstrating 3D finite-strain
  explicit impact of an OFHC Copper bar coupled to \texttt{libvumat\_jc.so} with
  $\bar{\mathbf{F}}$ projection and bulk viscosity in \pkg{dolfinx\_explicit}.},
  label={lst:mwe}
]
# Run in parallel with zero MPI boilerplate:
#   PYTHONPATH=src OMP_NUM_THREADS=1 mpirun -n 4 python mwe.py
import numpy as np
from mpi4py import MPI
from dolfinx import mesh
from preprocessing.config import MaterialConfig
from materials.vumat_material import VUMATMaterialModel
from solvers.explicit_driver import ExplicitDynamicsSolver

comm = MPI.COMM_WORLD
domain = mesh.create_box(
    comm, [[0.0, 0.0, 0.0], [1e-2, 1e-2, 5e-2]], [4, 4, 10],
    cell_type=mesh.CellType.hexahedron,
)

# 1. Bind any compiled Abaqus-compatible VUMAT shared library directly
mat = MaterialConfig(rho=8960.0, E=124.0e9, nu=0.34)
model = VUMATMaterialModel(
    lib_path="src/materials/libvumat_jc.so",
    props=[124e9, 0.34, 90e6, 292e6, 0.31, 0.025, 1.0,      # [$\cmath{E, \nu, A, B, n, C, \dot{\epsilon_0}}$,\
        1.09, 293.0, 1356.0, mat.rho*383.0, 0.9],           # $\cmath{m, T_{\text{ref}}, T_{\text{melt}}, \rho * c_p, \chi}$]
    nstatev = 3,
    ndim=3,
)

# 2. Configure 3D finite-strain explicit solver (F-bar + bulk viscosity)
sim = ExplicitDynamicsSolver(
    domain=domain, material=mat, constitutive_model=model,
    nlgeom=True, f_bar=True, bulk_viscosity=True,   # b1=0.06, b2=1.2 by default
    dirichlet_bcs=[(2, lambda x: np.abs(x[:, 2]) < 1e-9)],
    v0=lambda x: np.column_stack([np.zeros(len(x)), np.zeros(len(x)),
                                  np.full(len(x), -150.0)]),
)

# 3. Run explicit time integration (adaptive CFL; pass dt=... for fixed step)
u, history = sim.run(t_end=40.0e-6, cfl=0.5)
if comm.rank == 0:
    h = history[-1]
    print(f"t={h['t']*1e6:.1f} us | KE={h['KE']:.2f} J | "
          f"IE={h['IE']:.2f} J | PD={h['PD']:.2f} J | err={h['err']:.2e}")
\end{lstlisting}

Three design choices are evident in \Cref{lst:mwe}. First, domain decomposition, ghost-value updates, and global $\lambda_{\min}$ CFL reductions are handled transparently by \pkg{DOLFINx} and the solver driver, allowing the exact same script to run serially or under \texttt{mpirun} without user-written MPI calls. Second, constitutive laws are fully decoupled from the solver through \texttt{VUMATMaterialModel}: any user-compiled Abaqus \texttt{VUMAT} shared library (\texttt{.so}) is bound directly by passing its library path, property vector \texttt{props}, and state-variable count \texttt{nstatev}, requiring zero modifications to the Python codebase (while bundled benchmark models also provide typed \texttt{@classmethod} factories such as \texttt{from\_johnson\_cook} and \texttt{from\_neo\_hookean} for convenience and reproducibility). Third, numerical stabilization modules (\texttt{nlgeom}, \texttt{f\_bar}, \texttt{bulk\_viscosity}) are exposed as orthogonal boolean flags, enabling controlled ablation studies while returning time-resolved kinetic, internal, and plastic dissipation histories alongside the discrete energy-balance error.

With the mathematical formulation, parallel bridge, and user interface established, \Cref{sec:results} evaluates \pkg{dolfinx\_explicit} through an automated verification suite, three canonical 3D dynamic benchmarks, and a hybrid MPI+OpenMP scaling study.


\section{Verification, Validation, and Performance Benchmarks}
\label{sec:results}

To demonstrate that the \texttt{VUMAT} bridge is model-agnostic, \pkg{dolfinx\_explicit} is exercised across distinct finite-strain Fortran \texttt{VUMAT} subroutines: an adiabatic, rate-dependent Johnson--Cook $J_2$ plasticity model (\texttt{vumat\_jc.f}) and a compressible Neo-Hookean hyperelastic model (\texttt{vumat\_nh.f}) in the 3D structural benchmarks below, alongside a pressure-sensitive crushable foam model (\texttt{vumat\_df.f}) in the automated verification suite. All kernels operate through the identical Green--Naghdi co-rotational interface, receiving the rotated kinematic measures ($\depshat$, $\U$) and returning the updated co-rotational Cauchy stress $\sighat$, internal state variables, and specific energies ($e_{\text{int}}$, $e_{\text{inel}}$). Each benchmark constitutive formulation is detailed in the subsection where it first appears.

\subsection{Automated Verification Suite}
\label{sec:verification}

Following standard code-verification practice~\citep{oberkampf2010verification}, \pkg{dolfinx\_explicit} ships with a 37-test automated \texttt{pytest} suite. It verifies the implementation against analytical solutions, invariance principles, and serial reference outputs in under $10\,\text{s}$ on a standard workstation. By design, the suite verifies algorithmic correctness and guards against regressions; physical validation against experimental benchmarks is addressed separately in the sections that follow. In the baseline tests, $\bar{\F}$-projection and artificial bulk viscosity are disabled so that objectivity, traction equilibrium, and undamped energy conservation are assessed without numerical regularization. Dedicated tests then isolate each optional feature and the Jaumann spin-frame path. \Cref{tab:verification_suite} organizes the full test matrix by domain, listing the elements, kernels, verifications, and pass criteria. Throughout, $\mathrm{KE}$, $\mathrm{IE}$, and $\mathrm{PD}$ denote kinetic energy, internal energy, and plastic dissipation, and $L_e$ denotes the characteristic element length. Pass thresholds reflect the error source isolated by each test. They span from bit-exact determinism and machine round-off in kinematic and parallel-parity identities to iterative constitutive tolerances and discrete explicit time-step energy bounds.

\begin{table}[!htbp]
\centering
\caption{Automated verification and regression suite (\texttt{pytest}, 37 tests) for \pkg{dolfinx\_explicit}, grouped by verification domain.}
\label{tab:verification_suite}
\footnotesize
\setlength{\tabcolsep}{4pt}
\renewcommand{\arraystretch}{1.15}
\begin{tabularx}{\linewidth}{@{}
  >{\raggedright\arraybackslash}p{0.22\linewidth}
  >{\raggedright\arraybackslash}p{0.17\linewidth}
  >{\raggedright\arraybackslash}X
  >{\raggedright\arraybackslash}p{0.24\linewidth}
@{}}
\toprule
Category (Tests) & Elements / Kernel & Verification Check & Pass Criterion \\
\midrule
\multicolumn{4}{@{}l}{\textbf{Block A: Continuum Mechanics \& Time Integration (20 tests)}} \\
\addlinespace[2pt]
Kinematics, Objectivity \& Jaumann Rate (9) & 2D/3D kernels, \texttt{Quad4}, \texttt{Hex8} (\texttt{vumat\_df}, \texttt{vumat\_jc})
  & Polar decomp., $\Delta\hat{\bm{\varepsilon}}$, PK1 pull-back \& rigid/pre-strained rotations ($15^\circ$--$180^\circ$)
  & $\|\Delta\hat{\bm{\varepsilon}}\|_\infty < 10^{-13}$; $\|\sig\|_\infty/E, \|\bm{f}_{\text{int}}\|_\infty/E < 10^{-12}$; rel.\ err.\ $< 10^{-12}$ \\
 & & Jaumann $180^\circ$ objectivity \& driver balance
  & $< 10^{-12}$ (obj.), $< 10^{-3}$ (energy) \\
\addlinespace[3pt]
Small- \& Finite-Strain Tractions (7) & \texttt{Quad4}, \texttt{Hex8}, \texttt{Tet4} (\texttt{vumat\_df})
  & Small-strain uniaxial stress/force \& finite-strain PK1 tractions (up to $60\%$)
  & Rel.\ err.\ $< 10^{-6}$ (uniaxial/PK1); $\lambda_{\min}$ ($\mathrm{rtol}=10^{-5}$, $\mathrm{atol}=10^{-12}$) \\
\addlinespace[3pt]
Dissipation, Energy \& Smoke (4) & \texttt{Quad4}, \texttt{Hex8} (\texttt{vumat\_df}, \texttt{vumat\_jc})
  & Cyclic compaction--unloading, 3D bar $\mathrm{KE}\leftrightarrow\mathrm{IE}$ \& \texttt{ExplicitSimulation} smoke
  & Monotonic $\mathrm{PD} > 0$, $\sigma_{xx}^{\text{res}} > 0$; err.\ $< 10^{-3}$ ($\mathrm{PD}=0$); finite, $\mathrm{IE} \ge 0$ \\
\midrule
\multicolumn{4}{@{}l}{\textbf{Block B: Constitutive VUMATs \& Shock/Thermal Upgrades (9 tests)}} \\
\addlinespace[2pt]
JC Plasticity \& Adiabatic Heating (2) & \texttt{Hex8} (8-QP); 1-QP adiabatic heating (\texttt{vumat\_jc})
  & 3D yield locus ($\bar{\varepsilon}^p > 0.05$), Taylor--Quinney $T$ \& softened flow stress
  & Rel.\ err.\ $< 10^{-12}$ ($T$), $< 10^{-6}$ ($\sigma_y$) \\
\addlinespace[3pt]
Foam Robustness (5) & 1-QP (\texttt{vumat\_df})
  & Shear stress/energy, read-only inputs, $\alpha$-yield ($\pm 0.1\%$), Peri\'c rate \& $70\%$ compaction
  & Rel.\ err.\ $< 10^{-12}$ / unchanged; return-map $< 100$ iters \\
\addlinespace[3pt]
$\bar{\F}$ \& Bulk Viscosity (2) & \texttt{Quad4}, \texttt{Hex8} (\texttt{vumat\_jc})
  & Constant $\det\bar{\F}$, $\F_{\text{iso}}$ invariance, \texttt{Hex8} locking relief ($\nu = 0.49$) \& Wilkins $p_{\text{bv}}$
  & $< 10^{-12}$ ($\bar{\F}$); $< 10^{-10}$ ($p_{\text{bv}}$); $\mathrm{IE}, \|\bm{f}_{\text{int}}\|_2 < 0.5\times$ unproj. \\
\midrule
\multicolumn{4}{@{}l}{\textbf{Block C: Parallelism \& Runtime Guardrails (8 tests)}} \\
\addlinespace[2pt]
OpenMP Chunking Parity (2) & \texttt{vumat\_df}, \texttt{vumat\_jc}
  & 512 mixed elastic/plastic QPs (\texttt{CHUNK=128}) vs.\ serial (\texttt{nblock=1})
  & Bit-for-bit ($0.0$) \\
\addlinespace[3pt]
MPI-vs.-Serial Invariance (2) & \texttt{Hex8} (\texttt{vumat\_jc})
  & 2-rank vs.\ 1-rank \texttt{mpirun} for elastic bar \& Jaumann dynamics
  & Rel.\ err.\ $\le 10^{-12}$ (bar), $\le 10^{-10}$ (Jaumann) \\
\addlinespace[3pt]
Pre-Flight, Inversion \& $L_e$ (4) & \texttt{Quad4}, \texttt{Tri3}, \texttt{Hex8}, \texttt{Tet4} (\texttt{vumat\_jc})
  & Pre-flight checks, NaN/drift \& $J \le 0$ aborts, and anisotropic $L_e$ bounds
  & Exact error + cell/coord; $L_e$ ($\mathrm{rtol}=10^{-12}$, $\mathrm{atol}=10^{-8}$) / bound \\
\bottomrule
\end{tabularx}
\end{table}

\begin{figure}[t]
    \centering
    \includegraphics[width=0.95\textwidth]{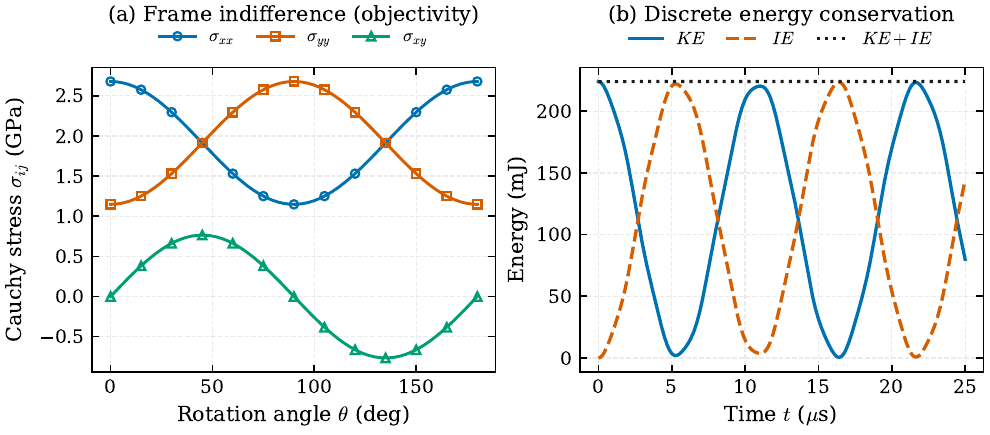}
    \caption{Representative verification results: (a) frame indifference (objectivity) of the Green--Naghdi co-rotational update on a uniaxially pre-strained 3D \texttt{Hex8} steel unit cube ($E = 200\,\text{GPa}$, $\nu = 0.3$, $\lambda_x = 1.01$, $\lambda_y = \lambda_z = 1$) under a $180^\circ$ superimposed rigid-body rotation. Numerical evaluations (symbols, $15^\circ$ increments) match the analytical tensor transformation $\sig(\theta) = \R(\theta)\sig_0\R(\theta)^T$ (solid curves) to $1.452\times 10^{-13}\,\text{GPa}$. (b) Discrete energy conservation ($\mathrm{KE}$, $\mathrm{IE}$, and $\mathrm{KE} + \mathrm{IE}$) over two complete $\mathrm{KE} \leftrightarrow \mathrm{IE}$ exchange cycles ($t \in [0, 25]\,\mu\text{s}$) in the fixed--fixed 3D \texttt{Hex8} copper bar regression benchmark ($0.04 \times 0.01 \times 0.01\,\text{m}$, $8 \times 2 \times 2$ mesh, $E = 124\,\text{GPa}$, $\nu = 0.34$, $\rho = 8960\,\text{kg/m}^3$, initial velocity $v_x(x,0) = v_0 \sin(\pi x/L)$ with $v_0 = 5\,\text{m/s}$, $\Delta t = 10^{-7}\,\text{s}$, $\mathrm{CFL} \approx 0.092$). Near-complete $\mathrm{KE} \leftrightarrow \mathrm{IE}$ exchange occurs ($\mathrm{KE}_0 \approx 224\,\text{mJ}$) with a bounded maximum relative energy error of $3.223\times 10^{-4}$, well below the $10^{-3}$ automated pass threshold.}
    \label{fig:verification_suite}
\end{figure}

\paragraph{Continuum Mechanics and Time Integration.}
Block~A audits the core mechanics pipeline across 2D and 3D formulations. Kinematic unit tests verify the polar decomposition ($\F = \R\U$), co-rotational strain increment ($\depshat$), and anisotropic first Piola--Kirchhoff pull-back ($\PK = J\sig\F^{-T}$). Frame indifference is then established under rigid and pre-strained rotations for both the default Green--Naghdi update and the optional Jaumann spin-frame rate. At the element level, assembled nodal forces are verified against analytical tractions across small- and finite-strain regimes alongside analytical $\lambda_{\min}$ recovery. The block concludes with cyclic compaction--unloading dissipation, undamped 3D bar dynamics via \texttt{ExplicitDynamicsSolver}, and end-to-end \texttt{ExplicitSimulation} smoke runs in both small- and finite-strain modes. \Cref{fig:verification_suite}(a) illustrates the corresponding 3D \texttt{Hex8} pre-strained objectivity benchmark, in which the spatial Cauchy stress components track $\R(\theta)\sig_0\R(\theta)^T$ to machine precision. \Cref{fig:verification_suite}(b) shows the bar energy trajectory, confirming near-complete $\mathrm{KE} \leftrightarrow \mathrm{IE}$ exchange with bounded total-energy drift.

\paragraph{Constitutive VUMATs and Optional Features.}
Block~B verifies the model-agnostic \texttt{VUMAT} bridge across two distinct elasto-plastic/viscoplastic kernels alongside the shock-stabilization and thermal upgrades. For the Johnson--Cook subroutine (\texttt{vumat\_jc.f}), tests confirm exact 3D yield-surface agreement across all eight \texttt{Hex8} quadrature points, together with adiabatic Taylor--Quinney heating and thermal softening. For the Deshpande--Fleck crushable-foam subroutine (\texttt{vumat\_df.f}), single-point verifications audit pure-shear work consistency, read-only input-buffer integrity, the $\alpha$-dependent yield ratio, and Peri\'c rate sensitivity. They also verify return-mapping convergence through deep nominal compaction ($\lambda = 0.30$). For stabilization, the $\bar{\F}$-projection tests confirm uniform cell Jacobians, invariance of the isochoric deformation gradient $\F_{\text{iso}}$ in 2D and 3D, and strong volumetric locking relief under near-incompressible bending. Finally, artificial bulk viscosity is verified against the analytical Wilkins pressure in compression. These tests also confirm that quadratic activation is suppressed in expansion and isochoric shear, leaving the constitutive stress state uncontaminated.

\paragraph{Parallel Execution and Runtime Guardrails.}
Block~C establishes shared- and distributed-memory determinism alongside the runtime safety layer. OpenMP sub-block chunking is verified against point-by-point serial evaluation across heterogeneous elastic and plastic quadrature states for both constitutive kernels. Distributed MPI execution is similarly verified against serial reference trajectories for both the elastic bar and the Jaumann-rate dynamic case. On the safety side, pre-flight guardrails validate material constants and lumped-mass positivity before time stepping begins. Collective MPI aborts are also verified for non-finite states, runaway energy drift, and element inversion ($J \le 0$), requiring exact reporting of the offending rank, local cell index, and centroid. The suite closes by confirming analytical values and conservative CFL bounds for $L_e$ on anisotropic 2D and 3D element geometries.

\subsection{3D Taylor Anvil Impact (OFHC Copper)}
\label{sec:taylor_anvil}

To validate the three-dimensional finite-strain kinematics, rate- and temperature-dependent plasticity, and dynamic time-step control under severe plastic deformation, we simulate the classic Taylor anvil impact of an oxygen-free high-conductivity (OFHC) copper cylinder against a frictionless rigid wall~\citep{wilkins1973impact,johnson1988evaluation}.

\paragraph{Problem Setup.}
A quarter-symmetry cylinder of initial length $L_0 = 25.4\,\text{mm}$ and radius $R_0 = 3.8\,\text{mm}$ is discretized in \pkg{Gmsh} using a structured O-grid of $3{,}456$ eight-node hexahedral (\texttt{Hex8}) elements ($n_{\text{rad}} = 6$, $n_{\text{ax}} = 32$), avoiding degenerate wedge elements along the cylinder axis. Symmetry boundary conditions ($u_x = 0$ on $x=0$, $u_y = 0$ on $y=0$) are enforced on the two meridian planes, while the impact face ($z = 0$) is constrained against axial penetration ($u_z = 0$) and free to expand radially. The cylinder is initialized with a uniform axial velocity $v_0 = -190\,\text{m/s}$ and integrated to $t_{\text{end}} = 80\,\mu\text{s}$ at a Courant factor $\text{CFL} = 0.5$. All four ablation configurations share this fixed spatial discretization and Courant factor so that response differences isolate constitutive and stabilization effects directly.

\paragraph{Constitutive Model (\texttt{vumat\_jc.f}).}
The cylinder is modeled as an adiabatic, rate- and temperature-dependent Johnson--Cook $J_2$ elastoplastic solid~\citep{johnson1983constitutive}, implemented as a standalone Abaqus-compatible \texttt{VUMAT}. The flow stress is given by the multiplicative decomposition
\begin{equation}
    \sigma_y(\bar{\varepsilon}^p, \dot{\bar{\varepsilon}}^p, T)
    = \left[A + B(\bar{\varepsilon}^p)^n\right]
      \left[1 + C \ln\!\left(\frac{\dot{\bar{\varepsilon}}^p}{\dot{\varepsilon}_0}\right)\right]
      \left[1 - (T^*)^m\right],
    \label{eq:jc_flow}
\end{equation}
where $A, B, n$ govern isotropic strain hardening, $C$ and $\dot{\varepsilon}_0$ control logarithmic strain-rate hardening (active for $\dot{\bar{\varepsilon}}^p = \Delta\bar{\varepsilon}^p/\Delta t > \dot{\varepsilon}_0$), and $m$ governs thermal softening via the homologous temperature $T^* = \operatorname{clamp}\!\left((T - T_{\text{ref}})/(T_{\text{melt}} - T_{\text{ref}}),\, 0,\, 0.999\right)$. Setting $m = 0$ recovers the isothermal limit.

Given the isotropic elastic trial deviatoric stress $\bm{s}^{\text{tr}}$ and trial von Mises stress $q_{\text{tr}} = \sqrt{\frac{3}{2}\bm{s}^{\text{tr}}:\bm{s}^{\text{tr}}}$, plastic flow ($q_{\text{tr}} > \sigma_y$) is integrated by classical radial return mapping. With elastic shear modulus $G = E / [2(1 + \nu)]$, the plastic strain increment $\Delta\bar{\varepsilon}^p$ is obtained from the scalar Newton--Raphson residual
\begin{equation}
    R(\Delta\bar{\varepsilon}^p) = q_{\text{tr}} - 3G\,\Delta\bar{\varepsilon}^p - \sigma_y(\bar{\varepsilon}^p_n + \Delta\bar{\varepsilon}^p, \Delta\bar{\varepsilon}^p/\Delta t, T_n) = 0,
    \label{eq:jc_residual}
\end{equation}
converged to a relative tolerance of $10^{-10}$, followed by radial deviatoric scaling $\bm{s}_{n+1} = (1 - 3G\,\Delta\bar{\varepsilon}^p/q_{\text{tr}})\bm{s}^{\text{tr}}$ while preserving the trial hydrostatic pressure $p_{\text{tr}}$. When adiabatic heating is active ($m > 0$), the local temperature is updated explicitly from the plastic work via:
\begin{equation}
    \Delta T = \frac{\chi}{\rho_0 c_p}\,\sigma_y\,\Delta\bar{\varepsilon}^p,
    \qquad
    T_{n+1} = \min\!\left(T_n + \Delta T,\; T_{\mathrm{melt}}\right).
    \label{eq:jc_adiabatic}
\end{equation}
where $\chi$ is the Taylor--Quinney inelastic heat fraction and $\rho_0 c_p$ is the reference volumetric heat capacity supplied via \texttt{PROPS(11)} (accurate for isochoric $J_2$ metal plasticity where elastic dilatation is small, $J \approx 1$); the solver-updated midpoint density $\rho_{\mathrm{mid}} = \rho_0 / J_{\mathrm{mid}}$ passed through the \texttt{VUMAT} \texttt{density} argument is used for the specific internal and inelastic energy updates.

The kernel stores three state variables ($\bar{\varepsilon}^p$, $\dot{\bar{\varepsilon}}^p$, $T$) and updates specific internal and inelastic energies at each integration point. Standard OFHC copper parameters~\citep{johnson1983constitutive} are used throughout: $\rho_0 = 8960\,\text{kg/m}^3$, $E = 124\,\text{GPa}$, $\nu = 0.34$, $A = 90\,\text{MPa}$, $B = 292\,\text{MPa}$, $n = 0.31$, $C = 0.025$, $\dot{\varepsilon}_0=1.0\,\text{s}^{-1}$, $m = 1.09$, $T_{\text{ref}} = 293\,\text{K}$, $T_{\text{melt}} = 1356\,\text{K}$, $c_p = 383\,\text{J/(kg}\cdot\text{K)}$, and Taylor--Quinney fraction $\chi = 0.9$.

\paragraph{Ablation Study and Experimental Validation.}
Four solver configurations are evaluated to isolate the roles of adiabatic thermal softening ($m = 1.09$ vs.\ isothermal $m = 0$), $\bar{\F}$ volumetric projection~\citep{desouzaneto1996design} for mitigating volumetric locking in nearly incompressible $J_2$ plasticity, and linear--quadratic bulk viscosity (BV) for shock stabilization. \Cref{tab:taylor_anvil_ablation} compares the final length $L_f$, final mushroomed foot radius $R_f$, and maximum relative energy balance error against the experimental measurements of~\citet{johnson1988evaluation} ($L_f = 16.20\,\text{mm}$, $R_f = 6.75\,\text{mm}$).

\begin{table}[t]
\centering
\caption{3D Taylor Anvil Impact (OFHC Copper, $v_0 = 190\,\text{m/s}$, $t_{\text{end}} = 80\,\mu\text{s}$): comparison against \citet{johnson1988evaluation}.}
\label{tab:taylor_anvil_ablation}
\footnotesize
\renewcommand{\arraystretch}{1.15}
\begin{tabular}{@{} l c c c c c @{}}
\toprule
Configuration & $L_f$ (mm) & Err.\ $L_f$ (\%) & $R_f$ (mm) & Err.\ $R_f$ (\%) & Max Energy Err. \\
\midrule
Isothermal $\mathrm{Hex8}$ & 15.99 & -1.29 & 5.41 & -19.85 & 4.17e-04 \\
Adiabatic $\mathrm{Hex8}$ + BV & 15.89 & -1.91 & 5.45 & -19.26 & 1.07e-02 \\
Adiabatic $\bar{\mathbf{F}}\text{-Hex8}$ & 16.50 & +1.85 & 7.13 & +5.62 & 8.03e-04 \\
Adiabatic $\bar{\mathbf{F}}\text{-Hex8}$ + BV & 16.49 & +1.79 & 7.12 & +5.49 & 1.06e-02 \\
\midrule
Experiment~\citep{johnson1988evaluation} & 16.20 & --- & 6.75 & --- & --- \\
\bottomrule
\end{tabular}
\end{table}

\begin{figure}[t]
    \centering
    \includegraphics[width=0.92\textwidth]{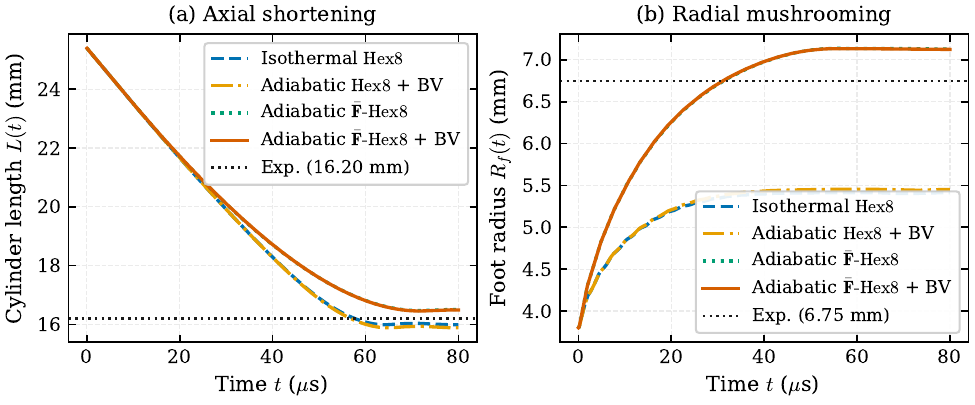}
    \caption{Evolution of (a) cylinder length $L(t)$ and (b) impact-face foot radius $R_f(t)$ for the 3D OFHC copper Taylor anvil benchmark ($L_0 = 25.4\,\text{mm}$, $R_0 = 3.8\,\text{mm}$, $3{,}456$ \texttt{Hex8} cells / $12{,}573$ DOFs, $v_0 = -190\,\text{m/s}$, $\mathrm{CFL} = 0.5$, $t_{\text{end}} = 80\,\mu\text{s}$) across the four ablation configurations (Isothermal \texttt{Hex8}, Adiabatic \texttt{Hex8} + BV, Adiabatic $\bar{\F}\text{-Hex8}$, and Adiabatic $\bar{\F}\text{-Hex8}$ + BV), compared with the experimental final dimensions of~\citet{johnson1988evaluation} ($L_f = 16.20\,\text{mm}$, $R_f = 6.75\,\text{mm}$).}
    \label{fig:taylor_geometry}
\end{figure}

\begin{figure}[t]
    \centering
    \includegraphics[width=0.92\textwidth]{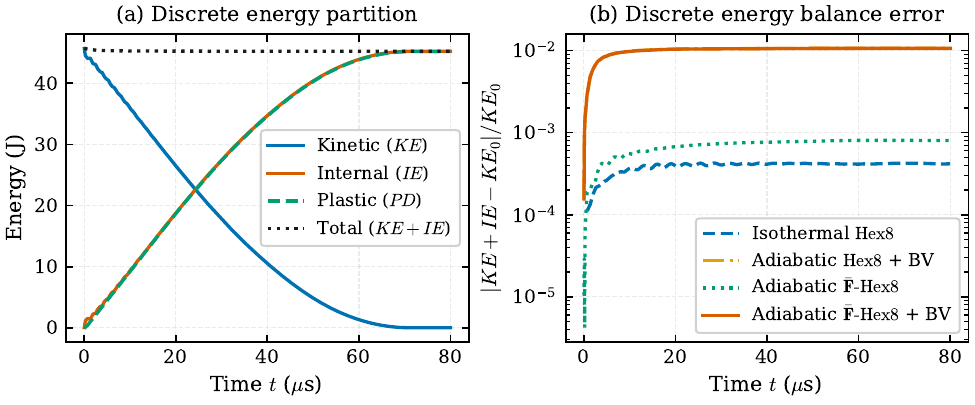}
    \caption{Discrete energy diagnostics for the 3D OFHC copper Taylor anvil benchmark ($3{,}456$ \texttt{Hex8} cells / $12{,}573$ DOFs, $v_0 = -190\,\text{m/s}$, $\mathrm{CFL} = 0.5$, $t \in [0, 80]\,\mu\text{s}$): (a) kinetic ($\mathrm{KE}$), internal ($\mathrm{IE}$), plastic dissipation ($\mathrm{PD}$), and total ($\mathrm{KE} + \mathrm{IE}$) energy histories for the primary Adiabatic $\bar{\F}\text{-Hex8}$ + BV configuration; (b) relative discrete energy-balance error $|\mathrm{KE} + \mathrm{IE} - \mathrm{KE}_0| / \mathrm{KE}_0$ across all four ablation configurations (Isothermal \texttt{Hex8}, Adiabatic \texttt{Hex8} + BV, Adiabatic $\bar{\F}\text{-Hex8}$, and Adiabatic $\bar{\F}\text{-Hex8}$ + BV).}
    \label{fig:taylor_energy}
\end{figure}

As shown in \Cref{tab:taylor_anvil_ablation} and \Cref{fig:taylor_geometry}, standard fully integrated \texttt{Hex8} elements without $\bar{\F}$ projection suffer from severe volumetric locking under isochoric plastic flow, underpredicting the mushroomed foot radius by nearly $20\%$ ($R_f \approx 5.41\text{--}5.45\,\text{mm}$ vs.\ $6.75\,\text{mm}$) regardless of thermal softening. Enabling $\bar{\F}$ projection relieves volumetric locking immediately, bringing both final dimensions into close agreement with experiment ($L_f = 16.49\,\text{mm}$, $+1.79\%$; $R_f = 7.12\,\text{mm}$, $+5.49\%$ for Adiabatic $\bar{\F}\text{-Hex8}$ + BV). The slight overprediction of the final foot radius is physically consistent with the idealized frictionless rigid-wall boundary condition used here, whereas interfacial friction between the copper projectile and the target anvil in the experiment partially restrains radial spreading at the impact face.

\Cref{fig:taylor_energy} confirms that kinetic energy converts smoothly into internal and plastic work as the plastic front propagates up the bar, plateauing by $t \approx 65\,\mu\text{s}$. Without artificial damping, the discrete energy balance is conserved to better than $0.1\%$ ($4.27\times 10^{-4}$ and $8.06\times 10^{-4}$). Activating bulk viscosity introduces a controlled viscous dissipation of $\approx 1.06\%$ of the initial kinetic energy while damping high-frequency shock oscillations near the impact face.

\subsection{3D Hyperelastic Twisting Column}
\label{sec:twisting_column}

To verify frame indifference, reversible energy conservation, and volumetric-locking mitigation under large three-dimensional rotations, we consider the canonical twisting-column benchmark of Lee et al.~\cite{Lee2013} and Haider et al.~\cite{Haider2017}. Unlike the shock-dominated elastoplastic compression of \Cref{sec:taylor_anvil}, this test exercises a purely hyperelastic constitutive kernel under large-angle torsion and elastic recovery, directly confirming the modularity of the \texttt{VUMAT} bridge.

\paragraph{Problem Setup.}
A square-section column of dimensions $1\,\text{m} \times 1\,\text{m} \times 6\,\text{m}$ ($[-0.5, 0.5]^2 \times [0, 6]$) is discretized with a structured $6 \times 6 \times 36$ \texttt{Hex8} mesh ($1{,}296$ elements). The base ($z = 0$) is fully clamped ($\mathbf{u} = \mathbf{0}$), while all remaining faces are traction-free. An initial sinusoidal angular velocity field is prescribed about the $z$-axis:
\begin{equation}
  \mathbf{v}_0(x, y, z) = \Omega_0 \sin\!\left(\frac{\pi z}{2H}\right)
  \begin{bmatrix} -y \\ x \\ 0 \end{bmatrix},
  \qquad \Omega_0 = 105\,\text{rad/s}, \quad H = 6\,\text{m}.
\end{equation}
Four configurations are simulated to $t_{\text{end}} = 0.20\,\text{s}$ ($\text{CFL} = 0.4$, bulk viscosity disabled) to assess volumetric locking: standard \texttt{Hex8} and $\bar{\mathbf{F}}$-\texttt{Hex8} at both $\nu = 0.45$ and near-incompressible $\nu = 0.495$.

\paragraph{Constitutive Model (\texttt{vumat\_nh.f}).}
The column is modeled as a compressible Neo-Hookean hyperelastic solid ($\rho_0 = 1100\,\text{kg/m}^3$, $E = 17\,\text{MPa}$, $\nu \in \{0.45, 0.495\}$) implemented in a standalone Fortran subroutine (\texttt{vumat\_nh.f}). The kernel evaluates the co-rotational Cauchy stress
\begin{equation}
  \hat{\boldsymbol{\sigma}} = \frac{\mu}{J}(\mathbf{U}^2 - \mathbf{I}) + \frac{\lambda \ln J}{J}\mathbf{I},
  \qquad J = \det(\mathbf{U}),
\end{equation}
directly from the right stretch tensor $\mathbf{U} = \texttt{STRETCHNEW}$ passed by the bridge, where $\lambda$ and $\mu$ are the Lam\'e parameters.

\begin{figure}[!htbp]
  \centering
  \includegraphics[width=\textwidth]{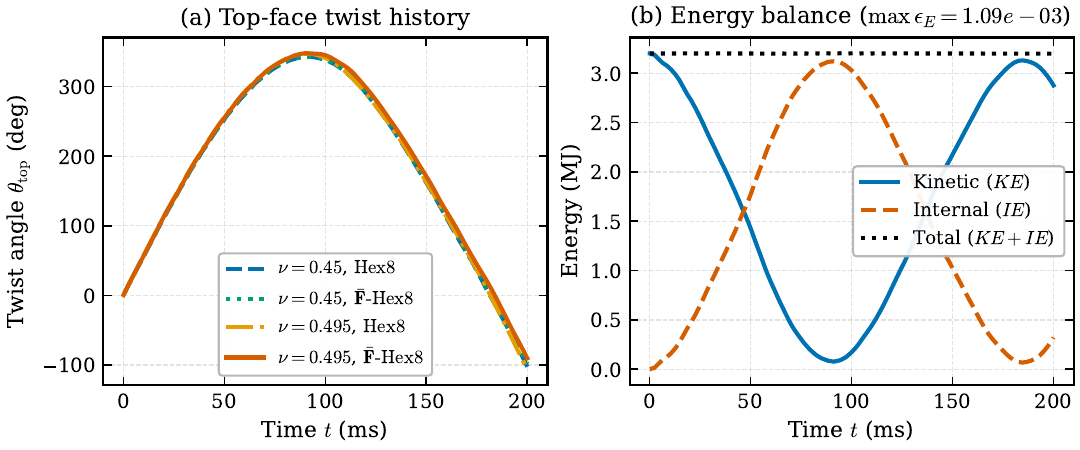}
  \caption{3D Neo-Hookean twisting column ($\Omega_0 = 105\,\text{rad/s}$): (a) unwrapped top-face twist angle $\theta_{\text{top}}(t)$ comparing standard \texttt{Hex8} and $\bar{\mathbf{F}}$-\texttt{Hex8} at $\nu = 0.45$ and $\nu = 0.495$; (b) reversible kinetic ($\mathrm{KE}$), internal ($\mathrm{IE}$), and total ($\mathrm{KE}+\mathrm{IE}$) energy histories for $\nu = 0.495$ ($\bar{\mathbf{F}}$-\texttt{Hex8}), showing $\max \epsilon_E = 1.09 \times 10^{-3}$.}
  \label{fig:twisting_column}
\end{figure}

\begin{figure}[!htbp]
  \centering
  \includegraphics[width=\textwidth]{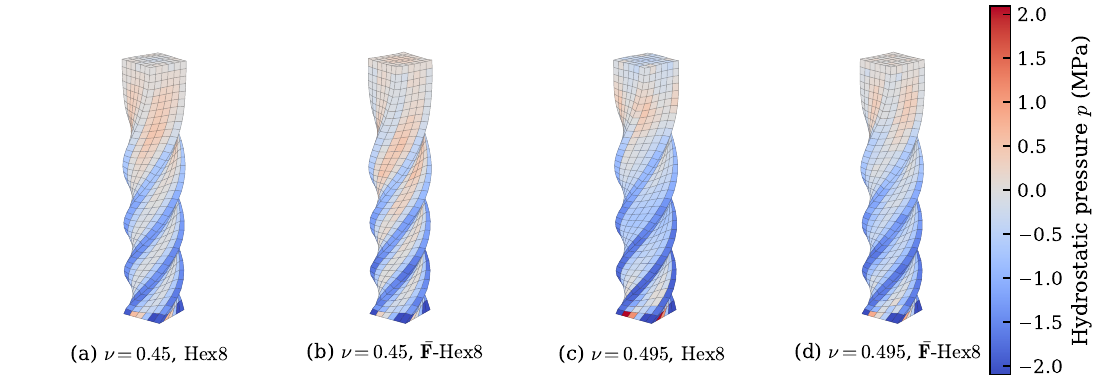}
  \caption{Deformed 3D twisting column at peak twist ($t = 90\,\text{ms}$) colored by cell hydrostatic pressure $p = -\tfrac{1}{3}\operatorname{tr}\boldsymbol{\sigma}$ (MPa) across the four locking-ablation cases: (a) $\nu = 0.45$, standard \texttt{Hex8}; (b) $\nu = 0.45$, $\bar{\mathbf{F}}$-\texttt{Hex8}; (c) $\nu = 0.495$, standard \texttt{Hex8}; and (d) $\nu = 0.495$, $\bar{\mathbf{F}}$-\texttt{Hex8}.}
  \label{fig:twisting_column_3d}
\end{figure}

\paragraph{Results and discussion.}
\Cref{fig:twisting_column}(a) plots the unwrapped top-face twist angle $\theta_{mathrm{top}}(t)$ across all four configurations. The column rotates smoothly to a peak twist of $\theta_{\mathrm{top}} \approx 345^\circ$ at $t \approx 92\, \text{ms}$, reverses direction, and unwinds through $0^\circ$ at $t \approx 183\, \text{ms}$ without instability. Because pure torsion is predominantly isochoric, global twist histories remain closely grouped across formulations; however the 3D hydrostatic pressure fields at peak twist ($t = 90\,\text{ms}$, \Cref{fig:twisting_column_3d}) expose pronounced volumetric locking at $\nu = 0.495$, where standard \texttt{Hex8} develops spurious pressure oscillations that are suppressed by the cell-wise $\bar{F}$ projection. \Cref{fig:twisting_column}(b) confirms reversible hyperelastic energy transfer at $\nu = 0.495$ ($\bar{\F}$-\texttt{Hex8}): over $97\%$ of the initial $3.20\,\text{MJ}$ kinetic energy converts into recoverable elastic strain energy at peak twist and returns upon unwinding, with the relative total-energy error bounded by $\max \epsilon_E = 1.09 \times 10^{-3}$.

\subsection{3D Impulsively Loaded Clamped Beam}
\label{sec:clamped_beam}

To complement the axisymmetric shock compression of \Cref{sec:taylor_anvil} and the hyperelastic torsion of \Cref{sec:twisting_column}, we evaluate \pkg{dolfinx\_explicit} on a classic structural-impact benchmark dominated by large-deflection elastoplastic bending and axial membrane stretching: an impulsively loaded, fully clamped aluminum beam adapted from \citet{menkes1973broken} and \citet{jones2012structural}. Once midpoint deflections exceed the beam thickness ($w_{\mathrm{mid}} / H > 1$), geometric nonlinearity shifts the load-carrying mechanism from pure flexural bending to finite-strain axial membrane tension, directly testing both the Green--Naghdi finite-strain formulation and incompressible plastic locking mitigation in bending.

\paragraph{Problem Setup and Constitutive Model.}
A rectangular Al~6061-T6 beam of full span $2L = 200\,\text{mm}$, width $b = 25.4\,\text{mm}$, and thickness $H = 6.35\,\text{mm}$ is modeled using double symmetry on the quarter domain $[0, L] \times [0, b/2] \times [-H/2, H/2]$, discretized with a structured $40 \times 4 \times 4$ \texttt{Hex8} mesh ($640$ elements). Symmetry conditions are applied at the midspan ($u_x = 0$ on $x = 0$) and longitudinal centerplane ($u_y = 0$ on $y = 0$), while the support face ($x = L$) is fully clamped ($\bm{u} = \bm{0}$). The material is modeled using \texttt{vumat\_jc.f} (\Cref{sec:taylor_anvil}) with published adiabatic Al~6061-T6 Johnson--Cook parameters~\citep{lesuer2001modeling}: $\rho_0 = 2700\,\text{kg/m}^3$, $E = 69\,\text{GPa}$, $\nu = 0.33$, $A = 324\,\text{MPa}$, $B = 114\,\text{MPa}$, $n = 0.42$, $C = 0.002$, $\dot{\varepsilon}_0=1.0\,\text{s}^{-1}$, $m = 1.34$, $T_{\text{ref}} = 293\,\text{K}$, $T_{\text{melt}} = 925\,\text{K}$, $c_p = 896\,\text{J/(kg}\cdot\text{K)}$, and $\chi = 0.9$. A uniform initial transverse velocity $v_z(0) = v_0$ is prescribed across the free span in the Mode~I ductile regime ($v_0 \in \{40, 70, 100\}\,\text{m/s}$), and each case is integrated to $t_{\mathrm{end}} = 1.2\,\text{ms}$ ($\mathrm{CFL} = 0.45$, bulk viscosity disabled). To isolate volumetric locking under plastic bending, the intermediate case ($v_0 = 70\,\text{m/s}$) is executed with both standard \texttt{Hex8} and $\bar{\mathbf{F}}$-\texttt{Hex8}.

\begin{figure}[t]
    \centering
    \includegraphics[width=0.95\textwidth]{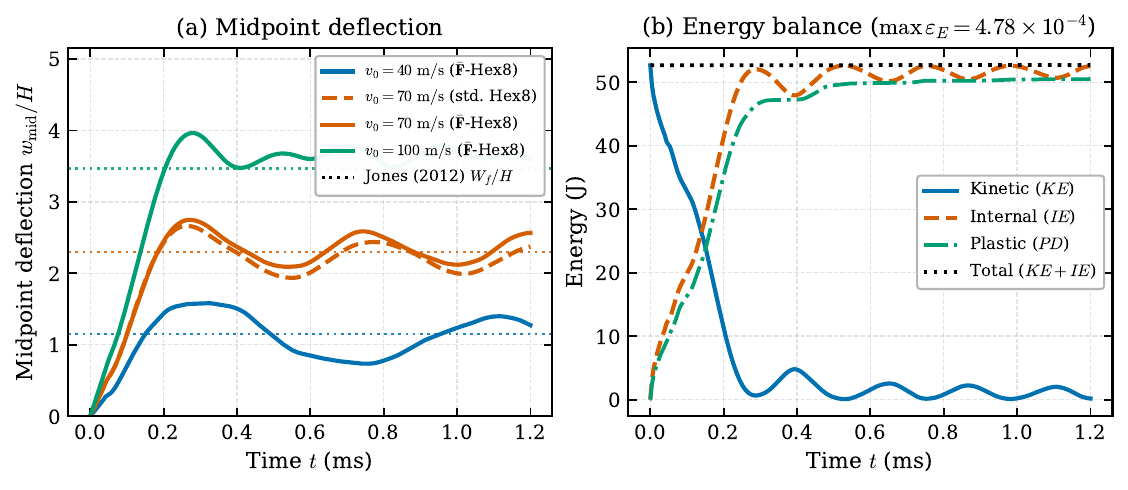}
    \caption{3D impulsively loaded clamped Al~6061-T6 beam benchmark: (a) normalized midpoint deflection histories $w_{\mathrm{mid}}(t)/H$ for $v_0 \in \{40, 70, 100\}\,\text{m/s}$ compared against the circumscribing finite-deflection rigid-plastic permanent-set prediction of \citet{jones2012structural}, including standard \texttt{Hex8} vs.\ $\bar{\mathbf{F}}$-\texttt{Hex8} at $v_0 = 70\,\text{m/s}$; and (b) quarter-domain discrete energy balance ($\mathrm{KE}$, $\mathrm{IE}$, $\mathrm{PD}$, and $\mathrm{KE} + \mathrm{IE}$) for $v_0 = 70\,\text{m/s}$ ($\bar{\mathbf{F}}$-\texttt{Hex8}), showing $\max \epsilon_E = 4.78 \times 10^{-4}$.}
    \label{fig:clamped_beam}
\end{figure}

\paragraph{Results and Discussion.}
\Cref{fig:clamped_beam}(a) compares the normalized midpoint deflection histories $w_{\mathrm{mid}}(t)/H$ against the finite-deflection rigid-plastic permanent-set solution of \citet{jones2012structural},
\begin{equation}
  \frac{W_f}{H} = \frac{1}{2}\left(\sqrt{1 + \frac{3\lambda}{4}} - 1\right),
  \qquad \lambda = \frac{4\rho_0 v_0^2 L^2}{\sigma_0 H^2},
  \label{eq:jones_beam}
\end{equation}
evaluated at $\sigma_0 = A = 324\,\text{MPa}$. Across all three velocities, the beam rapidly decelerates via plastic hinge formation at the clamped supports and midspan, reaching peak deflection at $t \approx 0.27\text{--}0.32\,\text{ms}$ ($w_{\mathrm{mid}}/H \approx 1.58$, $2.75$, and $3.96$ for $v_0 = 40$, $70$, and $100\,\text{m/s}$, respectively) before settling into elastic springback vibrations centered closely around the rigid-plastic analytical bounds ($W_f/H = 1.15$, $2.30$, and $3.47$). Consistent with physical expectations, the relative amplitude of elastic springback decreases with increasing impulse velocity as plastic dissipation dominates the energy budget. At $v_0 = 70\,\text{m/s}$, standard \texttt{Hex8} exhibits artificial stiffening from incompressible plastic locking in bending, underpredicting both the peak and mean permanent deflections relative to $\bar{\mathbf{F}}$-\texttt{Hex8}. \Cref{fig:clamped_beam}(b) confirms the discrete energy balance for $v_0 = 70\,\text{m/s}$ ($\bar{\mathbf{F}}$-\texttt{Hex8}): of the initial $52.7\,\text{J}$ quarter-domain kinetic energy, $89.7\%$ ($47.2\,\text{J}$) is dissipated into plastic work within $0.35\,\text{ms}$, reaching $95.9\%$ ($50.5\,\text{J}$) by $t = 1.2\,\text{ms}$ after secondary yielding during rebound, while the remaining elastic strain energy exchanges reversibly with kinetic energy during free vibration with a maximum relative total-energy error of $\max \epsilon_E = 4.78 \times 10^{-4}$.

\subsection{Comparative Runtime Benchmarks and Hybrid Parallel Scaling}
\label{sec:scaling}

All timing and scalability experiments are conducted on the Nautilus cluster (\texttt{standard} partition, \texttt{short} QOS) at the GLiCID computing facility (Nantes Universit\'{e})~\citep{glicid_nautilus} on dual-socket AMD EPYC~9474F nodes (96 cores across two 48-core NUMA domains, SMT disabled, 377~GiB RAM). The exact software modules, build flags, runtime bindings, and sweep layout are summarized below and provided in \texttt{slurm\_bench\_unified.sbatch} in the \pkg{dolfinx\_explicit} repository.

\begin{tcolorbox}[
  float=!tbp,
  colback=gray!5,
  colframe=black!45,
  colupper=blue!65!black,
  title={Benchmark Environment and Sweep Specification},
  fonttitle=\bfseries\small,
  boxsep=4pt,
  left=6pt,
  right=6pt,
  top=5pt,
  bottom=5pt
]
\small\ttfamily\raggedright
\textbf{[DOLFINx toolchain]} gcc/13.1.0, openmpi/ucx/4.1.8\_%
gcc\_13.1.0\_ucx\_1.17.0\_rdma\_46.0\_pmix4, fenicsx/test, gmsh/4.11.1\_gnu (Python 3.11.4, DOLFINx 0.10.0.post4, \pkg{PETSc} 3.25.2)\\[6pt]
\textbf{[VUMAT build]} gfortran -O3 -fopenmp -fPIC -shared -ffixed-line-length-none -fdefault-real-8 -fdefault-double-8 src/materials/vumat\_pywrap.f90 src/materials/vumat\_jc.f -o src/materials/libvumat\_jc.so\\[6pt]
\textbf{[Abaqus toolchain]} \pkg{Abaqus/Explicit} 6.25 (abaqus/6.25-gem), intel/compiler/2023.1.0, python/3.11.4 (I\_MPI\_HYDRA\_BOOTSTRAP=ssh, I\_MPI\_HYDRA\_BOOTSTRAP\_EXEC=ssh, I\_MPI\_FABRICS=shm)\\[6pt]
\textbf{[Thread/rank policy]} OMP\_PLACES=cores, OMP\_PROC\_BIND=close, OMP\_NUM\_THREADS=1 for pure MPI sweeps; per-job cap ntasks=32 ($P \times T \le 32$), $N_{\mathrm{rep}} = 3$\\[6pt]
\textbf{[Repo script]} benchmarks/abaqus\_comparisons/%
cluster\_job\_mgmt/slurm\_bench\_unified.sbatch
\end{tcolorbox}

\subsubsection{Benchmark Protocol and Formulation}\label{sec:bench_protocol}
We organize the performance evaluation into two complementary parts: \emph{end-to-end} Taylor anvil simulations comparing \pkg{dolfinx\_explicit} against \pkg{Abaqus/Explicit}~6.25, and \emph{standalone \texttt{VUMAT} bridge} microbenchmarks isolating constitutive-kernel execution and hybrid MPI+OpenMP behavior. All end-to-end runs solve the 3D OFHC copper Taylor anvil impact problem using an adiabatic formulation with linear and quadratic bulk viscosity, pairing $\bar{\mathbf{F}}$-projected \texttt{Hex8} elements in \pkg{dolfinx\_explicit} with fully integrated \texttt{C3D8} elements in \pkg{Abaqus/Explicit}~6.25. Here, \texttt{C3D8} is chosen over \pkg{Abaqus/Explicit}'s default one-point \texttt{C3D8R} element to match the eight-Gauss-point constitutive workload per element; unlike naive displacement-based full integration, \pkg{Abaqus/Explicit}'s \texttt{C3D8} formulation internally applies finite-strain selectively reduced volumetric integration (constant element volumetric strain) to prevent incompressible locking~\citep{abaqus2022}, ensuring a physically consistent, locking-free comparison. Each configuration executes $N_{\mathrm{rep}} = 3$ repetitions on the same node allocation, and wall-clock times are reported as $\mathrm{mean} \pm \mathrm{std}$. Across all \pkg{dolfinx\_explicit} and bridge sweeps, MPI ranks and OpenMP threads are core-bound (\texttt{--map-by ppr:\$P:node:PE=\$T --bind-to core}) under the thread-pinning policy above, whereas \pkg{Abaqus/Explicit} uses its native Intel MPI shared-memory launcher (\texttt{--cpus \$P}).

Let $T(k)$ denote the mean elapsed time across repetitions at worker count $k$ (MPI ranks $P$ or OpenMP threads $T$). Relative to a baseline runtime $T_{\mathrm{ref}}$ at reference count $k_{\mathrm{ref}}$, speedup and parallel efficiency are
\begin{equation}
  S(k) = \frac{T_{\mathrm{ref}}}{T(k)}, \qquad E(k) = \frac{S(k)}{k / k_{\mathrm{ref}}} \times 100\%.
  \label{eq:speedup_efficiency}
\end{equation}
Unless noted otherwise, $k_{\mathrm{ref}} = 1$ ($T_{\mathrm{ref}} = T(1)$); for the fine-mesh end-to-end sweep, $P_{\mathrm{ref}} = 4$, and we denote the corresponding metrics by $S_4(P)$ and $E_4(P)$.

\subsubsection{End-to-End Physics Consistency and MPI Scaling}\label{sec:bench_e2e}
Coarse-mesh runs ($n_{\mathrm{rad}} = 6$, $n_{\mathrm{ax}} = 32$, $3{,}456$ \texttt{Hex8} elements, $27{,}648$ quadrature points) integrate to $t_{\mathrm{end}} = 80\,\mu\text{s}$ over $P \in \{1, 2, 4, 8, 16, 32\}$ ranks at $T = 1$. Fine-mesh runs ($n_{\mathrm{rad}} = 12$, $n_{\mathrm{ax}} = 64$, $27{,}648$ \texttt{Hex8} elements, $221{,}184$ quadrature points) integrate to $t_{\mathrm{end}} = 20\,\mu\text{s}$ over $P \in \{4, 8, 16, 32\}$ ranks ($T = 1$), starting at $P_{\mathrm{ref}} = 4$ to avoid prolonged low-rank runtimes and cluster contention. In all end-to-end runs, \pkg{dolfinx\_explicit} advances with stretch-adaptive central-difference stepping at $\mathrm{CFL} = 0.5$ (\cref{eq:dynamic_cfl}), while \pkg{Abaqus/Explicit} uses its default automatic time incrementation (global estimation, initialized element-by-element) with no mass scaling. On the coarse mesh ($80\,\mu\text{s}$), \pkg{dolfinx\_explicit} and \pkg{Abaqus/Explicit} require $12{,}957$ and $2{,}737$ increments, respectively ($4.73\times$ ratio); on the fine mesh ($20\,\mu\text{s}$), they require $3{,}002$ and $949$ increments, respectively ($3.16\times$ ratio). Because element counts and time horizons differ between tiers, coarse and fine runtimes are evaluated within each tier rather than compared directly across tiers.

\begin{figure}[!htbp]
  \centering
  \includegraphics[width=0.88\textwidth]{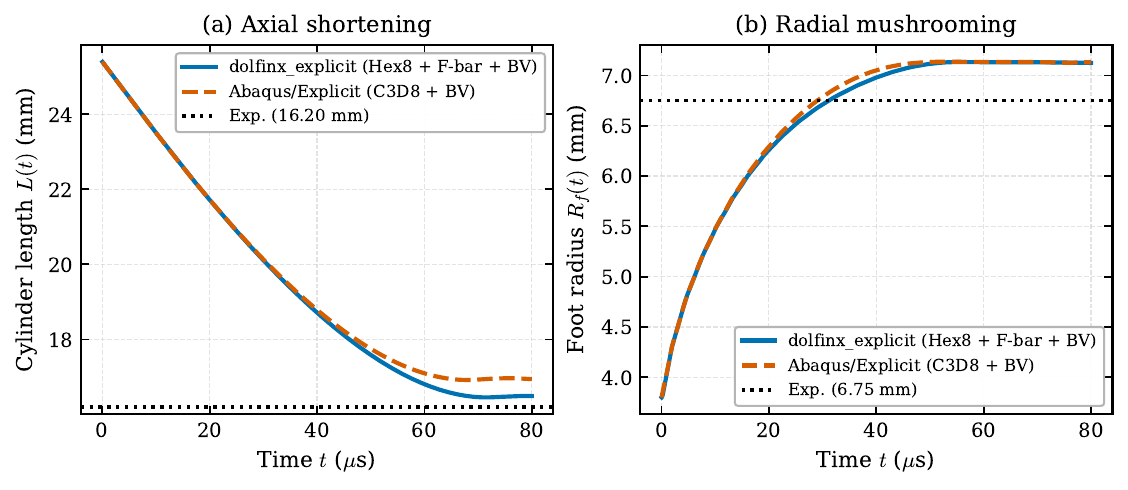}
  \caption{Taylor anvil time-history comparison between \pkg{dolfinx\_explicit} ($\bar{\F}$ active + BV) and \pkg{Abaqus/Explicit}~6.25 (\texttt{C3D8} + BV) on the coarse mesh ($80\,\mu\text{s}$, $3{,}456$ \texttt{Hex8} elements): (a)~axial shortening $L(t)$ and (b)~radial mushrooming $R_f(t)$, shown against the experimental final dimensions of \citet{johnson1988evaluation}.}
  \label{fig:taylor_comparison}
\end{figure}

Before comparing wall-clock times, \Cref{fig:taylor_comparison} confirms physical consistency between \pkg{dolfinx\_explicit} and \pkg{Abaqus/Explicit}~6.25 on the coarse mesh. Both solvers yield closely matched radial mushrooming histories, reaching final foot radii of $R_f = 7.12\,\text{mm}$ ($+5.55\%$ vs.\ the $6.75\,\text{mm}$ measurement of \citet{johnson1988evaluation}) in \pkg{dolfinx\_explicit} and $R_f = 7.13\,\text{mm}$ ($+5.6\%$) in \pkg{Abaqus/Explicit} at $t = 80\,\mu\text{s}$ (differing by $< 0.1\%$). For axial shortening, \pkg{dolfinx\_explicit} predicts $L_f = 16.49\,\text{mm}$ ($+1.79\%$ vs.\ $16.20\,\text{mm}$), whereas \pkg{Abaqus/Explicit} predicts $L_f = 16.94\,\text{mm}$ ($+4.57\%$); this $2.78$ percentage-point difference reflects minor formulation-level distinctions between the two solvers. In particular, the unweighted quadrature-point volume averaging on distorted O-grid cells (Footnote~\ref{fn:quad_mean}) differs from \pkg{Abaqus/Explicit}'s exact element-volume ratio, alongside differences in internal-force assembly, bulk-viscosity length scaling, and adaptive step sizing. Both solvers also maintain bounded relative energy balance residuals throughout impact ($1.06\%$ in \pkg{dolfinx\_explicit} and $0.65\%$ in \pkg{Abaqus/Explicit}, primarily reflecting active bulk-viscosity dissipation).

\begin{figure}[!htbp]
  \centering
  \includegraphics[width=\textwidth]{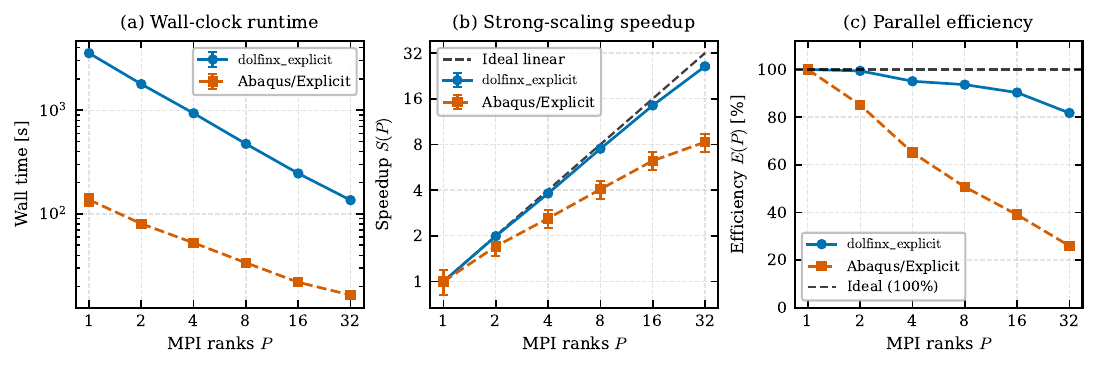}
  \caption{Coarse-mesh ($80~\mu\text{s}$, $3{,}456$ Hex8 elements, $27{,}648$ quadrature points) end-to-end MPI strong scaling ($T = 1$, $N_{\mathrm{rep}} = 3$, $\mathrm{mean} \pm \mathrm{std}$) comparing \pkg{dolfinx\_explicit} ($\bar{\mathbf{F}}$ active + BV) and \pkg{Abaqus/Explicit}~6.25 across MPI ranks $P$ ($\log_2$ horizontal axis on all panels): (a)~wall-clock runtime ($\log_{10}$ vertical axis), (b)~strong-scaling speedup $S(P)$ ($\log_2$ vertical axis) against ideal linear scaling, and (c)~parallel efficiency $E(P)$ (linear vertical axis).}
  \label{fig:e2e_scaling_coarse}
\end{figure}

\Cref{fig:e2e_scaling_coarse} and \Cref{tab:abaqus_comparison} summarize the coarse-mesh end-to-end MPI strong-scaling results. On the coarse mesh ($80~\mu\text{s}$), \pkg{dolfinx\_explicit} wall-clock time drops from $3548.27 \pm 7.66~\text{s}$ at $P = 1$ to $135.68 \pm 2.79~\text{s}$ at $P = 32$. This yields a strong-scaling speedup of $S(32) = 26.15\times$ and a parallel efficiency of $E(32) = 81.7\%$ (remaining above $90.3\%$ through $P = 16$). A linearized runtime fit of Amdahl's law to these coarse-mesh runtimes gives an effective serial fraction of only $f_{\mathrm{eff}} \approx 0.93\%$, confirming that time-step work remains predominantly rank-local. By contrast, \pkg{Abaqus/Explicit} drops from $136.78 \pm 18.51~\text{s}$ at $P = 1$ to $16.50 \pm 0.15~\text{s}$ at $P = 32$, corresponding to $S(32) = 8.29\times$ and $E(32) = 25.9\%$.

\begin{table}[!htbp]
  \centering
  \caption{End-to-end Taylor anvil wall-clock runtime ($\mathrm{mean} \pm \mathrm{std}$, $N_{\mathrm{rep}} = 3$, $T = 1$), speedup $S$, parallel efficiency $E$, and runtime ratio for \pkg{dolfinx\_explicit} (DFX; $\bar{\mathbf{F}}$ active + BV) and \pkg{Abaqus/Explicit}~6.25 (ABQ; \texttt{C3D8} + BV) on the coarse ($80~\mu\text{s}$, $3{,}456$ cells, $12{,}573$ DOFs, $27{,}648$ QPs, $P_{\mathrm{ref}} = 1$) and fine ($20~\mu\text{s}$, $27{,}648$ cells, $91{,}455$ DOFs, $221{,}184$ QPs, $P_{\mathrm{ref}} = 4$, reporting $S_4$ and $E_4$) meshes.}
  \label{tab:abaqus_comparison}
  \footnotesize
  \setlength{\tabcolsep}{3.5pt}
  \begin{tabular*}{\textwidth}{@{\extracolsep{\fill}}lcccccc@{}}
    \toprule
    Tier &
    $P$ &
    \makecell[c]{DFX\\Time [s]} &
    \makecell[c]{DFX\\$S$ ($E$)} &
    \makecell[c]{ABQ\\Time [s]} &
    \makecell[c]{ABQ\\$S$ ($E$)} &
    \makecell[c]{Ratio\\DFX/ABQ} \\
    \midrule
    Coarse ($80~\mu\text{s}$) & $1$ & $3548.27 \pm 7.66$ & $1.00\times$ ($100.0\%$) & $136.78 \pm 18.51$ & $1.00\times$ ($100.0\%$) & $25.9\times$ \\
    Coarse ($80~\mu\text{s}$) & $2$ & $1784.33 \pm 4.50$ & $1.99\times$ ($99.4\%$) & $80.35 \pm 0.56$ & $1.70\times$ ($85.1\%$) & $22.2\times$ \\
    Coarse ($80~\mu\text{s}$) & $4$ & $933.08 \pm 4.03$ & $3.80\times$ ($95.1\%$) & $52.54 \pm 0.75$ & $2.60\times$ ($65.1\%$) & $17.8\times$ \\
    Coarse ($80~\mu\text{s}$) & $8$ & $473.64 \pm 0.65$ & $7.49\times$ ($93.6\%$) & $33.75 \pm 0.69$ & $4.05\times$ ($50.7\%$) & $14.0\times$ \\
    Coarse ($80~\mu\text{s}$) & $16$ & $245.53 \pm 0.03$ & $14.45\times$ ($90.3\%$) & $21.92 \pm 0.07$ & $6.24\times$ ($39.0\%$) & $11.2\times$ \\
    Coarse ($80~\mu\text{s}$) & $32$ & $135.68 \pm 2.79$ & $26.15\times$ ($81.7\%$) & $16.50 \pm 0.15$ & $8.29\times$ ($25.9\%$) & $8.2\times$ \\
    \hline
    Fine ($20~\mu\text{s}$) & $4$ & $1778.26 \pm 7.89$ & $1.00\times$ ($100.0\%$) & $150.39 \pm 4.91$ & $1.00\times$ ($100.0\%$) & $11.8\times$ \\
    Fine ($20~\mu\text{s}$) & $8$ & $922.38 \pm 1.51$ & $1.93\times$ ($96.4\%$) & $84.24 \pm 0.88$ & $1.79\times$ ($89.3\%$) & $10.9\times$ \\
    Fine ($20~\mu\text{s}$) & $16$ & $459.50 \pm 4.75$ & $3.87\times$ ($96.8\%$) & $49.36 \pm 0.13$ & $3.05\times$ ($76.2\%$) & $9.3\times$ \\
    Fine ($20~\mu\text{s}$) & $32$ & $233.37 \pm 3.81$ & $7.62\times$ ($95.2\%$) & $33.78 \pm 1.69$ & $4.45\times$ ($55.6\%$) & $6.9\times$ \\
    \bottomrule
  \end{tabular*}
\end{table}

\begin{figure}[!htbp]
  \centering
  \includegraphics[width=\textwidth]{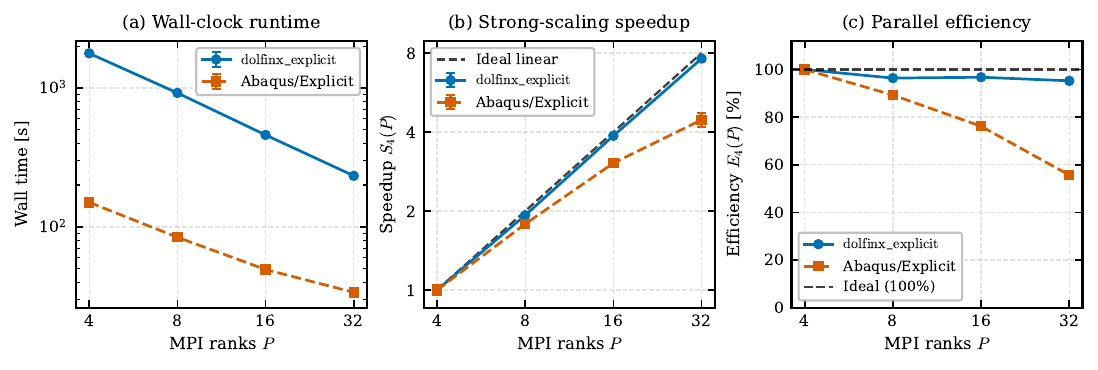}
  \caption{Fine-mesh ($20~\mu\text{s}$, $27{,}648$ Hex8 elements, $221{,}184$ quadrature points) end-to-end MPI strong scaling ($T = 1$, $P \in \{4, 8, 16, 32\}$, $N_{\mathrm{rep}} = 3$, $\mathrm{mean} \pm \mathrm{std}$, $P_{\mathrm{ref}} = 4$ baseline) comparing \pkg{dolfinx\_explicit} ($\bar{\mathbf{F}}$ active + BV) and \pkg{Abaqus/Explicit}~6.25 across MPI ranks $P$ ($\log_2$ horizontal axis on all panels): (a)~wall-clock runtime ($\log_{10}$ vertical axis), (b)~relative speedup $S_4(P)$ ($\log_2$ vertical axis) against ideal linear scaling, and (c)~relative parallel efficiency $E_4(P)$ (linear vertical axis).}
  \label{fig:e2e_scaling_fine}
\end{figure}

On the fine mesh ($20~\mu\text{s}$, $P_{\mathrm{ref}} = 4$; \Cref{fig:e2e_scaling_fine} and \Cref{tab:abaqus_comparison}), \pkg{dolfinx\_explicit} scales from $1778.26 \pm 7.89~\text{s}$ at $P = 4$ down to $233.37 \pm 3.81~\text{s}$ at $P = 32$. This corresponds to $S_4(32) = 7.62\times$ out of an ideal $8\times$ gain, preserving $E_4(32) = 95.2\%$ parallel efficiency because the $8\times$ larger element count amortizes halo communication and global reductions. Over the same rank range, \pkg{Abaqus/Explicit} scales from $150.39 \pm 4.91~\text{s}$ to $33.78 \pm 1.69~\text{s}$ ($S_4(32) = 4.45\times$, $E_4(32) = 55.6\%$).

However, in absolute wall-clock terms, \pkg{Abaqus/Explicit} remains faster across all tested core counts, with the total runtime ratio narrowing from $25.9\times$ at $P = 1$ (coarse) to $8.2\times$ at $P = 32$ (coarse) and $6.9\times$ at $P = 32$ (fine). A substantial portion of this gap stems from the conservative global-stretch $\mathrm{CFL} = 0.5$ increment policy in \pkg{dolfinx\_explicit}, which executes $4.73\times$ (coarse) and $3.16\times$ (fine) more steps than \pkg{Abaqus/Explicit}'s automatic time incrementation; normalized per time step, \pkg{dolfinx\_explicit} is $5.48\times$ slower at $P = 1$ (coarse: $273.9$ vs.\ $50.0\,\text{ms/step}$) and only $1.74\times$ (coarse: $10.5$ vs.\ $6.0\,\text{ms/step}$) to $2.18\times$ (fine: $77.7$ vs.\ $35.6\,\text{ms/step}$) slower at $P = 32$, with the remaining overhead attributable to Python-level time-stepping orchestration relative to \pkg{Abaqus/Explicit}'s fully compiled low-level loop. Within this trade-off, \pkg{dolfinx\_explicit} offers near-linear MPI scalability, open-source extensibility without licensing constraints, and transparent access to every kinematic and constitutive stage. Future releases of \pkg{dolfinx\_explicit} will target profiling and migrating Python-level time-stepping overhead into compiled kernels.

\subsubsection{Standalone \texttt{VUMAT} Bridge Scaling}\label{sec:bench_bridge}
To isolate the OpenMP-parallelized Fortran \texttt{VUMAT} layer from mesh generation, finite-element assembly, and global MPI communication, standalone bridge tests execute $200$ consecutive constitutive updates ($N_{\mathrm{rep}} = 3$) on synthetic quadrature-point arrays. We sweep $P \in \{1, 2, 4, 8\}$ and $T \in \{1, 2, 4\}$ at representative coarse ($N_{\mathrm{qp}}^{\mathrm{loc}} = 1{,}728$ quadrature points per rank, matching the coarse Taylor anvil mesh partitioned across $16$ ranks) and fine ($N_{\mathrm{qp}}^{\mathrm{loc}} = 65{,}536$, representing a heavy fine-mesh partition comparable to $P = 4$ on the $221{,}184$-point fine mesh) block sizes. Additionally, we run a 10-point geometric sweep from $1{,}728$ to $65{,}536$ quadrature points at $P = 1$ for $T \in \{1, 2, 4\}$ to map OpenMP thread speedup across local workload sizes.

\begin{figure}[!htbp]
  \centering
  \includegraphics[width=\textwidth]{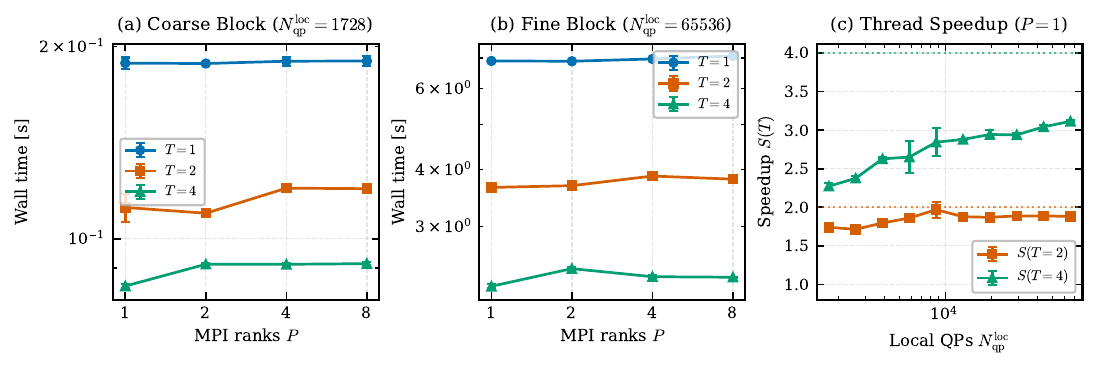}
  \caption{Standalone \texttt{VUMAT} bridge scaling ($200$ steps, $N_{\mathrm{rep}} = 3$, $\mathrm{mean} \pm \mathrm{std}$): wall-clock runtime ($\log_{10}$ vertical axis) across MPI ranks $P \in \{1, 2, 4, 8\}$ (evenly spaced in $\log_2 P$) and OpenMP threads $T \in \{1, 2, 4\}$ for (a)~coarse ($N_{\mathrm{qp}}^{\mathrm{loc}} = 1{,}728$) and (b)~fine ($N_{\mathrm{qp}}^{\mathrm{loc}} = 65{,}536$) per-rank quadrature blocks, paired with (c)~OpenMP thread speedup $S(T)$ relative to $T = 1$ (linear vertical axis) versus per-rank quadrature count ($\log_{10}$ horizontal axis) at $P = 1$.}
  \label{fig:bridge_pt_matrices}
\end{figure}

\Cref{fig:bridge_pt_matrices} presents the resulting bridge timings across MPI ranks, OpenMP threads, and local quadrature block sizes. In panels~(a) and~(b), wall-clock time remains nearly flat as $P$ increases from $1$ to $8$ at fixed local workload and thread count. For example, at $T = 1$, runtime varies from $0.188~\text{s}$ to $0.190~\text{s}$ on the coarse block and from $6.897~\text{s}$ to $7.072~\text{s}$ on the fine block. This confirms weak-scaling independence across MPI ranks with negligible inter-rank memory contention.

Furthermore, OpenMP thread parallelism accelerates constitutive execution on both tiers, with stronger efficiency at larger per-rank quadrature counts. On the coarse block, increasing $T$ from $1$ to $4$ reduces bridge wall time from $0.188~\text{s}$ to $0.084~\text{s}$ at $P = 1$ ($2.23\times$ speedup) and from $0.190~\text{s}$ to $0.091~\text{s}$ at $P = 8$ ($2.08\times$). On the fine block, wall time drops from $6.897~\text{s}$ to $2.219~\text{s}$ at $P = 1$ ($3.11\times$) and from $7.072~\text{s}$ to $2.322~\text{s}$ at $P = 8$ ($3.05\times$). Panel~(c) traces this progression continuously at $P = 1$: $S(T = 2)$ rises from $1.74\times$ to a peak of $1.97\times$ at $8{,}695$ points before settling near $1.88\times$, while $S(T = 4)$ climbs from $2.27\times$ at $1{,}728$ quadrature points to $2.84\times$ by $8{,}695$ points and $3.11\times$ at $65{,}536$ points. The compiled Fortran \texttt{VUMAT} kernel itself achieves a $3.86\times\text{--}3.93\times$ speedup at $T = 4$ on the fine block ($6.578\,\text{s} \to 1.702\,\text{s}$ at $P = 1$), closely approaching ideal linear scaling. Total bridge speedup plateaus near $3.1\times$, however, because single-threaded Python-side buffer preparation (contiguous array packing and workspace indexing prior to the \texttt{ctypes} call) increases from $2.7\%\text{--}3.5\%$ of the combined preparation-plus-kernel runtime at $T=1$ to $17.5\%\text{--}25.5\%$ at $T = 4$.

 Consequently, hybrid MPI+OpenMP is most effective when per-rank quadrature counts are large or when constitutive evaluations are computationally intensive.

\section{Conclusions and Future Work}
\label{sec:conclusions}

We have presented \pkg{dolfinx\_explicit}, an open-source, MPI-parallel 3D finite-strain explicit solid dynamics solver built on \pkg{DOLFINx} and \pkg{PETSc} that executes unmodified, ABI-compliant Abaqus Fortran \texttt{VUMAT} subroutines directly from Python. By combining a Total Lagrangian central-difference leapfrog formulation, incrementally objective Green--Naghdi co-rotational kinematics, cell-wise $\bar{\F}$ volumetric projection, linear--quadratic bulk viscosity, and stretch-adaptive CFL time-step control with a two-layer \texttt{iso\_c\_binding}/\texttt{ctypes} bridge, the framework preserves full constitutive portability between \pkg{DOLFINx} and \pkg{Abaqus/Explicit}. Persistent Fortran-contiguous workspaces eliminate per-step heap allocations, while bridge-level OpenMP \texttt{NBLOCK} sub-block chunking (\texttt{CHUNK = 128}, \texttt{SCHEDULE(GUIDED)}) enables hybrid MPI+OpenMP execution for any thread-safe \texttt{VUMAT} without requiring OpenMP directives in legacy constitutive code.

The solver was audited through a 37-test automated \texttt{pytest} verification suite covering 2D/3D rigid-body objectivity, analytical small- and finite-strain tractions, constitutive robustness across viscoplastic metal (\texttt{vumat\_jc.f}) and crushable foam (\texttt{vumat\_df.f}) models, shock and thermal stabilization, bit-for-bit OpenMP chunking invariance, discrete energy conservation, and machine-precision MPI-vs.-serial invariance ($\le 10^{-12}$). Across three canonical 3D dynamic benchmarks---OFHC copper Taylor anvil impact, a large-rotation ($\approx 345^\circ$) Neo-Hookean twisting column with $\bar{\F}$ pressure stabilization at $\nu = 0.495$, and an impulsively loaded clamped Al~6061-T6 beam---\pkg{dolfinx\_explicit} reproduces experimental measurements, published analytical bounds, and one-to-one \pkg{Abaqus/Explicit}~6.25 predictions while maintaining tight discrete energy balance.

Cluster benchmarks on the Nautilus facility demonstrate strong MPI scalability up to $32$ cores on the 3D Taylor anvil problem, achieving $26.15\times$ speedup ($81.7\%$ parallel efficiency; effective serial fraction $f_{\mathrm{eff}} \approx 0.93\%$) on the coarse mesh and $7.62\times$ speedup relative to $P = 4$ ($95.2\%$ efficiency) on the fine mesh. In standalone bridge microbenchmarks, the compiled Fortran \texttt{VUMAT} kernel reaches $3.86\times\text{--}3.93\times$ OpenMP speedup on $4$ threads at heavy per-rank workloads ($N_{\mathrm{qp}}^{\mathrm{loc}} = 65{,}536$), while total bridge speedup plateaus near $3.1\times$ as single-threaded Python-side buffer preparation grows to $17.5\%\text{--}25.5\%$ of combined runtime. In total wall-clock time, \pkg{Abaqus/Explicit}~6.25 remains $6.9\times\text{--}25.9\times$ faster across all tested core counts; however, \pkg{dolfinx\_explicit} executes $3.16\times\text{--}4.73\times$ more increments under its conservative global-stretch $\mathrm{CFL} = 0.5$ policy. Normalized per time step, \pkg{dolfinx\_explicit} is $5.48\times$ slower at $P = 1$ (coarse) and only $1.74\times\text{--}2.18\times$ slower at $P = 32$, with the remaining overhead stemming from Python-level time-stepping orchestration relative to \pkg{Abaqus/Explicit}'s fully compiled low-level loop. These measurements establish clear performance boundaries for the current release. On the modeling front, the present scope is restricted to 2D and 3D full-integration continuum elements without general contact, element erosion, structural (shell/beam) formulations, or reduced-integration hourglass stabilization.

Three extensions are planned to address these limitations and broaden the framework's applicability. First, profiling and migrating remaining Python-level time-stepping and buffer-preparation hot paths into compiled kernels, paired with element-local CFL time-step estimation, will directly target the wall-clock gap relative to commercial explicit codes and raise hybrid bridge efficiency. Second, general surface-to-surface and self-contact formulations (such as penalty, mortar, or explicit Nitsche methods) alongside mapping-Jacobian-weighted $\bar{\F}$ integration will extend impact modeling beyond the current kinematic and frictionless boundary conditions. Third, packaging the solver as a \texttt{pip}-installable distribution with a \texttt{compile\_vumat} CLI helper, pinned Conda/Docker environments, and continuous-integration regression testing will streamline adoption by external users. More broadly, by releasing the verified finite-strain explicit solver, \texttt{VUMAT} bridge, and reproducible benchmark suite openly, we invite researchers in impact mechanics, shock and wave propagation, and other high-strain-rate applications to adopt, benchmark, and extend \pkg{dolfinx\_explicit} with their own legacy and newly developed constitutive subroutines.

\section*{Code Availability and Reproducibility}
The source code for \pkg{dolfinx\_explicit} (\texttt{v0.10.1}), Fortran \texttt{VUMAT} constitutive kernels and wrapper, automated \texttt{pytest} verification suite, and benchmark/scaling scripts are openly available under the MIT License at \url{https://github.com/bhanups1991/dolfinx_explicit} and archived on Zenodo at \url{https://doi.org/10.5281/zenodo.25131740} (\texttt{10.5281/zenodo.25131740}).

\section*{Declaration of generative AI and AI-assisted technologies in the writing process}
During the preparation of this work, the authors used Google Gemini in order to assist with software refactoring, automated test-suite scaffolding, and language polishing of the manuscript. After using this tool, the authors manually audited, verified, and edited all code, numerical results, and text as needed and take full responsibility for the content of the published article.

\section*{Acknowledgments}
This research used resources of the GLiCID Computing Facility (Ligerien Group for Intensive Distributed Computing, \url{https://doi.org/10.60487/glicid}, Pays de la Loire, France).

\bibliographystyle{unsrtnat}
\bibliography{5.references/references}

\end{document}